%% file: main.tex
\documentclass[11pt]{article}
\usepackage[hmargin=1in,vmargin=1in]{geometry}
\usepackage{amsmath,amssymb,amsthm}
\usepackage[T1]{fontenc}
\usepackage{lmodern}
\usepackage{microtype}
\usepackage{enumitem}
\setlist{itemsep=1pt,topsep=2pt}
\usepackage{algorithm}
\usepackage[noend]{algpseudocode}
\usepackage{tikz}
\usetikzlibrary{arrows.meta,decorations.pathreplacing}
\usepackage[hidelinks]{hyperref}
\hypersetup{
  pdftitle={Replaying an online algorithm: a $0.5255$-approximate bipartite matching under vertex updates in linear total time},
  pdfauthor={Joon Kim},
  pdfsubject={Dynamic Matching, Vertex Updates, Water-filling},
  pdfkeywords={dynamic-matching, vertex-update, water-filling}
}

\newtheorem{theorem}{Theorem}[section]
\newtheorem{lemma}[theorem]{Lemma}
\newtheorem{corollary}[theorem]{Corollary}

\theoremstyle{definition}
\newtheorem{definition}[theorem]{Definition}

\makeatletter
\renewcommand\paragraph{\@startsection{paragraph}{4}{\z@}%
  {1.3ex \@plus .4ex \@minus .2ex}{-1em}{\normalfont\normalsize\bfseries}}
\makeatother

\newcommand{\eps}{\varepsilon}
\newcommand{\xh}{\hat x}
\newcommand{\Cle}[1]{C_{\le #1}}
\newcommand{\polylog}{\operatorname{polylog}}
\newcommand{\poly}{\operatorname{poly}}
\algrenewcommand\algorithmicindent{1.3em}
\newcommand{\proc}[1]{\textup{\textsc{#1}}}

\title{Replaying an online algorithm:\\ a $0.5255$-approximate bipartite matching\\ under vertex updates in linear total time}
\author{Joon Kim\\
EECS, UC Berkeley\\
\texttt{joonkim1@berkeley.edu}
}

\date{December 2026}

\begin{document}
\maketitle
\begin{abstract}
We give a deterministic algorithm that maintains a matching of size at least
$0.5255\,\mu(G)$ in a bipartite graph $G$ under vertex insertions and
deletions, where $\mu(G)$ is the maximum matching size; more generally, the
ratio can be any constant below $0.5261\ldots$, the competitive ratio of Wang
and Wong's online algorithm. The amortised time is
$O(1)$ per inserted edge and per update, after $O(\log n)$ preprocessing, and
the guarantee holds against an adaptive adversary. For bipartite graphs this
answers a question of Le, Milenkovi\'c, Solomon and Vassilevska Williams. 
We concert the online algorithm of Wang and Wong that works for any arrival order into a maintenance algorithm. 
Our main idea is to act as if the arrivals come in decreasing degree order.
Then, when a vertex is inserted or deleted, we rewind the online algorithm to that spot, apply the update, 
then replay the suffix that has bounded degrees.
A lazy update scheme accounts for the fact that degrees change over time and amortizes the update time.
The decreasing degree and approximation slack allows laziness.

\end{abstract}

\input{1.Intro}

\input{2.OnlineRule}

\input{3.LazyRule}

\input{4.FastRerun}

\input{5.RemovingLogn}

\input{6.Rounding}

\input{7.Remarks}
\appendix
\input{appendix_A}

\include{Bib}
\end{document}

%% file: 1.Intro.tex
\section{Introduction}\label{sec:intro}

\subsection{The problem and the result}

A \emph{vertex update} to a graph either inserts a new vertex together with all
its edges to the vertices currently present, or deletes a vertex together with
all its edges. We are given a bipartite graph that changes by vertex updates,
and we want to maintain a large matching in it. Let $G_t$ be the graph after
update $t$ and $\mu(G_t)$ its maximum matching size. The input has size $K+U$,
where $U$ is the number of updates and $K$ the total number of edges supplied
with the insertions, and the goal is total time $\polylog(n)\cdot(K+U)$, where
$n$ bounds the number of vertices present at any one time.

This problem was studied by Le, Milenkovi\'c, Solomon and Vassilevska
Williams~\cite{LMSV22}. A \emph{maximal} matching is easy to maintain in $O(K)$
total time~\cite[Thm.~2]{LMSV22} and has size at least $\frac12\mu(G_t)$.
When one side of the bipartition is fixed, Le et al.\ beat $\frac12$ in
expectation against an oblivious adversary~\cite[Thm.~3]{LMSV22}. They ask
whether one can beat $\frac12$ when vertices on both sides may be inserted
and deleted~\cite[\S1.2.1]{LMSV22}.
Algorithms for the more general \emph{edge}
updates do not settle it: those that maintain a matching better than
$\frac12$ take time polynomial in $n$ or in the maximum degree per
update~\cite{BS15,BHN16,BS16,Waj20,BK21,BLM20}, while the polylogarithmic
ones~\cite{BKSW23,Beh23,ABR24} estimate the \emph{size} of a matching without maintaining one. To the best of the author's knowledge, the question had remained open; this paper answers it positively.

\begin{theorem}[Main result]\label{thm:main}
Consider a graph that starts empty, changes by vertex insertions and deletions,
is bipartite after every update, and never has more than $n$ vertices, where
$n\ge2$ is known in advance. Let $1/\beta=0.5261048\ldots$ be the competitive
ratio of Wang and Wong's online matching algorithm~\cite{WW15}
(Section~\ref{sec:bb}). For every fixed $\rho<1/\beta$ there is a
deterministic algorithm that maintains, after every update $t$, a matching
$M_t$ of the current graph $G_t$ with
\[
|M_t|\ \ge\ \rho\,\mu(G_t),
\]
in total time $O_\rho(K+U+\log n)$ on a word RAM with
$\Theta(\log(n+U))$-bit words. In particular, this holds with $\rho=0.5255$.
\end{theorem}

The constant hidden in $O_\rho$ grows as $\rho$ approaches $1/\beta$. The
proof gives the explicit bound
\begin{equation}\label{eq:ratio}
|M_t|\ \ge\ \frac{(1-\eps)^2(1-\varphi)}{\beta+77\delta}\ \mu(G_t)
\end{equation}
in terms of three slack parameters: the grid size $\delta$ of the online rule
(Section~\ref{sec:bb}), the laziness $\varphi$ of the replays
(Section~\ref{sec:snap}), and the accuracy $\eps$ of the rounding
(Section~\ref{sec:output}). The right-hand side tends to $\mu(G_t)/\beta$ as
the three parameters tend to $0$, and $\rho=0.5255$ is one such choice.

The matching is \emph{maintained} explicitly: it is stored as a list of edges,
and each update reports the edges that entered and left it. 
Graphs are simple: the neighbour list of an inserted vertex has no
repetitions. Neighbours are given by pointers to their records, or by ids in
$[n]$ resolved in $O(1)$ time per access via a lazily initialised array
without $O(n)$ setup (the standard technique, which assumes that a block of
uninitialised memory can be allocated in $O(1)$ time).
Because the algorithm is deterministic, the guarantee holds
against an adaptive adversary (one whose updates may depend on the algorithm's
previous outputs), and the two sides of the bipartite graph need
not be given. The algorithm first maintains a sparse fractional matching of
weight $\approx\mu(G_t)/\beta$ and rounds it lazily to an integral matching.
The $O(\log n)$ preprocessing allocates arrays indexed by $O(\log n)$ degree
ranges (together with a constant-size lookup table from
Appendix~\ref{app:ww}); afterwards the total time is linear in the input.

Three caveats are worth stating upfront. 1) The running time is amortised, not
worst-case. 2) A single update may replace many edges of the matching; only the
total number of matching changes, $O(K)$, is bounded. 3) The hidden constant
is large: even with careful engineering of the parameters and of the output
step, the algorithm is far slower than simple heuristics such as maintaining a
maximal matching, which also guarantee ratio $\frac12$ and perform well in
practice. Our result is of theoretical interest; we do not suggest the algorithm
for practical use.

\subsection{Roadmap}\label{sec:idea}

The paper builds the algorithm step by step, introducing each idea only when an
obstacle requires it. We first imagine a naive algorithm: maintain some internal order of vertex arrivals, regardless of the actual updates. Then, when an update happens, it suffices to remove the suffix starting from that vertex, apply the update, then reinsert the suffix. This is not efficient at face value, but the following steps give ways to repair it.
\begin{itemize}
\item \emph{Section~\ref{sec:bb}:} States a discrete variant of Wang and Wong's
online algorithm~\cite{WW15} as a black box (proved in Appendix~\ref{app:ww})
and shows how decreasing-degree order plus skipping no-op (``idle'') arrivals
cuts a replay from degree $d$ downwards from $O(nd)$ to $O(\mu d)$.
\item \emph{Section~\ref{sec:snap}:} Introduces lazy replays across $O(\log n)$
degree ranges (``bands'') and proves the core invariant: the asynchronously
replayed state is always one exact run of the online algorithm on a single
explicit graph close to $G_t$.
\item \emph{Section~\ref{sec:rerun}:} Implements fast skipping inside each
degree range to avoid idle arrivals and proves a general replay-payment lemma, yielding an
$O(U+K\log n)$ warm-up algorithm that already answers the question of Le et al.
\item \emph{Section~\ref{sec:linear}:} Removes the $\log n$ factor by matching
each degree range's replay threshold to its actual replay cost and always
replaying the lowest range that has reached its threshold, giving
$O(U+K+\log n)$ total time.
\item \emph{Section~\ref{sec:output} and Appendix~\ref{app:ww}:} Rounds the
sparse fractional matching to an integral matching $M_t$ via lazy
Hopcroft--Karp (proving Theorem~\ref{thm:main}); Appendix~\ref{app:ww}
constructs and analyses the fixed-grid online rule directly on the word RAM.
\end{itemize}

%% file: 2.OnlineRule.tex
\section{Replaying an online rule and skipping idle arrivals}\label{sec:bb}

In the \emph{online} fractional matching problem, vertices of a graph $H$ (not
necessarily bipartite; we will apply it to an internally maintained graph in
Section~\ref{sec:snapgraph} that need not be bipartite) arrive one at a time,
each revealing its edges to the
vertices already present. On each arrival, the algorithm must immediately and
irrevocably assign weights $x_e\ge0$ to the revealed edges so that every vertex
load $x(v):=\sum_{e\ni v}x_e$ stays at most $1$. Write $|x|:=\sum_ex_e$.

Wang and Wong~\cite{WW15} gave a deterministic, local \emph{water-filling} rule
achieving $|x|\ge r\,\mu(H)$ for \emph{any} arrival order, where
$r=1/\beta=0.5261048\ldots$ and $\beta=1.9007617\ldots$. Alongside $x$, the rule
maintains dual vertex weights $y_v\in[0,1]$ (a fractional vertex cover with
$y_p+y_q\ge1$ on every edge), raising the lowest-weighted earlier neighbours to
a common water level up to a budget. Their continuous rule can create edges with
arbitrarily small $1/\poly(n)$ weights, which would make rounding expensive
later; we therefore use a fixed-grid variant, \proc{LazyArrive}. 
We give
the following black-box theorem, 
proof formally treated in Appendix A.

\begin{theorem}[Fixed-grid Wang--Wong black box; proved in Appendix~\ref{app:ww}]\label{thm:lazy}
Fix a power of two $\delta\in(0,2^{-10}]$. There is a deterministic arrival rule
\proc{LazyArrive}$(q,N(q))$, running in $O((|N(q)|+1)/\delta)$ word-RAM
operations when vertex $q$ arrives with earlier neighbours $N(q)$, that
maintains exact edge weights $x_e\in\delta^2\mathbb{Z}_{\ge0}$ that are never overwritten and vertex weights $y_v\in\delta\mathbb{Z}\cap[0,1]$
that are initially $0$ and never decrease, reading and writing only $y_q$ and $y_p,x_{pq}$ for
$p\in N(q)$. On any graph $H$ in any arrival order:
\begin{enumerate}[label=(\alph*)]
\item every vertex load $x(v):=\sum_{e\ni v}x_e$ stays at most $1$, so $x$ is a
fractional matching at all times;
\item at the end, $|x|\ge r_\delta\,\mu(H)$ and
$\sum_v y_v\le(\beta+77\delta)\,|x|$, where
$r_\delta:=1/(\beta+77\delta)$;
\item every vertex is incident to at most $2/\delta$ edges $e$ with $x_e>0$;
\item every arrival that sets $y_q>0$ adds at least $0.062$ to $|x|$;
\item \emph{(Invisibility)} call a vertex $p$ \emph{saturated} if $y_p=1$ and
\emph{unsaturated} if $y_p<1$, and let $\mathrm{Sat}$ be the set of saturated
vertices. Then \proc{LazyArrive}$(q,N(q))$ and
\proc{LazyArrive}$(q,N(q)\setminus\mathrm{Sat})$ make the same changes to
$(x,y)$, in the same order. Call an arrival \emph{idle} if it changes no value
in $(x,y)$ and \emph{active} otherwise. An arrival is idle if and only if all
its earlier neighbours are saturated, and any active arrival with $y_q=0$
saturates at least one earlier neighbour.
\end{enumerate}
\end{theorem}

From now on $\delta$ is a fixed constant (so \proc{LazyArrive}$(q,N(q))$ runs in
$O(|N(q)|+1)$ time) and is treated as a black box.

\paragraph{Suffix replay and decreasing-degree order.}
Because \proc{LazyArrive} is deterministic and local, the values $(x,y)$ after
any prefix of an arrival order $v_1,\dots,v_n$ depend only on that prefix. That
immediately suggests a dynamic strategy: impose an arrival order on the current
vertices and store the run of \proc{LazyArrive} with an \emph{undo log} (a stack
recording overwritten values). When vertex $v_k$ is inserted or deleted, no
arrival before $v_k$ is affected: we can rewind $(x,y)$ to $v_1,\dots,v_{k-1}$
and replay the suffix from $v_k$ onwards.

How expensive is that suffix replay? Each replayed arrival at $q$ takes
$O(|N(q)|+1)\le O(\deg(q)+1)$ time. If we used the actual insertion order, deleting the oldest vertex
$v_1$---even if $\deg(v_1)=1$---would replay the entire graph for $O(1)$ input
work. Notice, however, that inserting or deleting a vertex $v$ of degree $d$
supplies or removes $d$ edges of input (and deletions can be charged to the
edge's earlier insertion). This motivates ordering vertices by \emph{decreasing
degree}: every vertex after $v$ in the order then has degree at most $d$, so
each replayed arrival in the suffix touches at most $d$ edges. 
Of course,
updating $v$ also changes its neighbours' degrees by $1$; Section~\ref{sec:bands}
relaxes exact degree order into $O(\log n)$ slack-window bands so neighbours
rarely shift position. 
Heuristically, this would mean that every update costs at most around $O(d\cdot|\text{suffix}|)$.

\paragraph{The star obstacle and skipping idle arrivals.}
Bounding the cost \emph{per suffix arrival} by $O(d)$ is still not enough when
there are $\Omega(n)$ vertices in the suffix. Consider a star graph $S_n$ whose
centre has degree $n-1$ and arrives first, followed by $n-1$ leaves of degree
$1$: updating a single leaf still leaves $\Omega(n)$ leaves in the suffix to be
replayed. In a vacuum, it seems that an adversary can always pick the worst such choice, e.g. the earliest leaf node in the star graph.

The invisibility property (Theorem~\ref{thm:lazy}(e)) resolves this. As the first few leaves arrive, they
raise the centre's dual weight $y$ until the centre becomes \emph{saturated}
($y=1$). Once the centre is saturated, every remaining leaf finds all
its earlier neighbours saturated and changes nothing at all---its arrival is
\emph{idle}, so a replay can skip it completely. In fact, in \emph{every}
graph, nearly all arrivals are idle, and only $O(\mu)$ arrivals are active:

\begin{lemma}[Few active arrivals]\label{lem:active}
In any run of \proc{LazyArrive} on any graph $H$, at most $19|x|$ arrivals are
active and at most $2|x|$ vertices are saturated at the end.
\end{lemma}

\begin{proof}
By Theorem~\ref{thm:lazy}(b), since every saturated vertex has $y_v=1$, at most
$\sum_vy_v\le(\beta+77\delta)|x|\le2|x|$ vertices are saturated at the end
(using $\delta\le2^{-10}$). By
Theorem~\ref{thm:lazy}(d), since edge weights are never overwritten, at most
$|x|/0.062\le16.2|x|$ arrivals set $y_q>0$. By Theorem~\ref{thm:lazy}(e), every
remaining active arrival has $y_q=0$ and saturates at least one earlier
neighbour; since $y$ never decreases, each vertex becomes saturated at most
once, giving at most $2|x|$ such arrivals and $(16.2+2)|x|=18.2|x|\le19|x|$
active arrivals in total.
\end{proof}

Because an arrival is active if and only if it has an unsaturated earlier
neighbour, a replay can find all active arrivals efficiently. This is described in detail in Section \ref{sec:twophase}. For now, let's focus on the fact that
replaying from degree
$d$ downwards then touches only $O(|x|)=O(\mu)$ active arrivals (since
$|x|\le2\mu(H)$ in any graph) at $O(d)$ work
each---cutting the replay cost from $O(nd)$ to $O(\mu d)$.

%% file: 3.LazyRule.tex
\section{Laziness, degree bands, and the snapshot graph}\label{sec:snap}

Even $O(\mu d)$ is too much to spend on a single update when $\mu$ is large.
To amortise that cost, we replay \emph{lazily}: if every update had degree
$\approx d$, waiting for $\approx\varphi\mu$ updates would accumulate
$\Theta(\varphi\mu d)$ edges of input---enough to pay for one $O(\mu d)$ replay
at $O(1/\varphi)$ work per edge, while losing only $O(\varphi)\mu$ in matching
weight (each pending vertex update changes $\mu$ by at most $1$). This is, however, too optimistic; every arrival can have varying degrees, and they also affect the degrees of vertices that arrived before. 
To resolve these two issues, we partition degrees into $O(\log n)$ exponential \emph{bands}. We will then show that only keeping track of the ``ballpark estimate'' of the degrees suffices for our algorithm.

Throughout Sections~\ref{sec:snap}--\ref{sec:linear}, $G_t$ is the graph after
update $t$, $\mu_t:=\mu(G_t)$, and $\varphi\in(0,10^{-3}]$ is our laziness
parameter. Sections~\ref{sec:snap}--\ref{sec:linear} prove the following
theorem, culminating in Section~\ref{sec:linear}.

\begin{theorem}[Dynamic fractional matching]\label{thm:frac}
For every fixed rational $\varphi\in(0,10^{-3}]$, the replay algorithm with
\proc{LazyArrive} maintains, after every update $t$, a fractional matching
$\xh$ of $G_t$ satisfying
\[
|\xh|\ \ge\ (1-\varphi)\,r_\delta\,\mu_t.
\]
Its total running time is $O(U+K/\varphi+\log n)$.
\end{theorem}

\subsection{Degree bands, vertex copies, and event weight}\label{sec:bands}

We partition positive degrees into $B:=\lfloor\log_2n\rfloor+1$ \emph{bands},
indexed by integers $i\in\{0,\dots,B-1\}$; we write \emph{band $i$} for the set
of vertices (more precisely, vertex copies, defined below) currently at index $i$
(isolated vertices of degree $0$ belong to no band). Our arrival order will sort
only by decreasing band index and can be arbitrary within each band; only the
upper degree bound~\ref{W:deg} below is needed for the replay-cost analysis.
When a vertex $v$ of degree $d\ge1$ is placed into a band, it goes into band
$i=\lfloor\log_2d\rfloor$, and stays in band $i$ as long as its degree remains
in the \emph{window}
\[
2^{i-1}\ \le\ \deg(v)\ <\ 2^{i+2}\qquad(\text{for }i=0:\ 1\le\deg(v)<4).
\]
Whenever an update pushes a vertex's degree outside its band's window (or
between $0$ and $\ge1$), the vertex \emph{moves}: it leaves its old band (if
any) and enters the band for its new degree (if $\deg\ge1$). The slack between
placement $[2^i,2^{i+1})$ and eviction outside $[2^{i-1},2^{i+2})$ yields two
invariants:
\begin{enumerate}[label=(W\arabic*)]
\item\label{W:deg} At the end of every update, every vertex in band $i$ has
fewer than $2^{i+2}$ neighbours.
\item\label{W:slow} A vertex is evicted from band $i$ only after its degree has
changed at least $\max(1,2^{i-1})$ times since placement (from $[2^i,2^{i+1})$,
reaching $<2^{i-1}$ or $\ge2^{i+2}$ takes $>2^{i-1}$ changes for $i\ge1$, and
at least $1$ change for $i=0$).
\end{enumerate}

\paragraph{Vertex copies.}
Whenever a vertex $v$ of $G_t$ enters band $i$ (\proc{Enter}), we create a
fresh \emph{copy} in band $i$, given a unique integer \emph{id} (assigned from a global counter; see Section 4.1). When $v$ is deleted, isolated, or moved (\proc{Leave}),
its current copy ends. Either transition (\proc{Enter} or \proc{Leave})
is an \emph{event of band $i$}, counted in a per-band counter $s_i$ (the number
of events in band $i$ since its last replay). At any moment, every
non-isolated vertex of $G_t$ has a unique \emph{current copy}, so distinct
current copies belong to distinct vertices of $G_t$.

Because every inserted edge is inserted once and deleted at most once, the
slack window~\ref{W:slow} bounds the weighted sum of all band events directly
by $O(K)$:

\begin{lemma}[Event weight]\label{lem:weight}
$\sum_{\text{all events}} 2^{\mathrm{band}(\mathrm{event})}\ \le\ 40K$.
In particular, there are at most $40K$ events.
\end{lemma}

\begin{proof}
Give $1$ token to each endpoint whenever an edge is inserted or deleted
($\le4K$ tokens in total), and follow a vertex $v$ of $G_t$ across its copies:
\begin{itemize}
\item \emph{Insertion into band $i=\lfloor\log_2d\rfloor$ ($d\ge1$):} weight
$2^i\le d$ insertion tokens (charge $\le1$ per token).
\item \emph{Deletion from band $i$:} weight $2^i\le2\deg(v)$ by the window's
lower bound $2^{i-1}\le\deg(v)$, paid by the $\deg(v)$ deletion tokens (charge
$\le2$ per token).
\item \emph{Move out of band $i$ (to band $i'$ or degree $0$):} by~\ref{W:slow},
$v$ accumulated at least $\max(1,2^{i-1})$ degree-change tokens while in band
$i$. Since $v$'s degree was $<2^{i+2}$ before the update and changed by $1$,
its new degree is at most $2^{i+2}$, so $i'\le i+2$. Leaving $i$ and entering
$i'$ (if any) together have weight at most $2^i+2^{i+2}=5\cdot2^i\le
10\max(1,2^{i-1})$ (charge $\le10$ per token).
\item \emph{Entering band $0$ from degree $0$:} weight $2^0=1$, paid by the token from the
edge raising $\deg(v)$ to $1$ (charge $1$ per token).
\end{itemize}
The four cases use disjoint token pools (insertion, deletion, while in a band,
and leaving degree $0$), so each of the $\le4K$ tokens is charged at most $10$,
totalling at most $40K$.
\end{proof}

\subsection{Stored run, replays, and the snapshot graph}\label{sec:snapgraph}

The algorithm maintains $(x,y)$ for a run of \proc{LazyArrive} on copies---the
\emph{stored run}---ordered by decreasing band index, together with an
\emph{undo log} recording every change to $(x,y)$ in arrival order, tagged with
the arriving band index $i$ (its \emph{tag}). Crucially, an arrival in band $i$
also logs its raises of $y_p$ at copies $p$ in higher bands, so reversing all
entries with tag $\le j$ restores $(x,y)$ to how it stood right after bands
$>j$ finished.

For each index $i\in\{0,\dots,B-1\}$, let $\tau_i$ be the moment band $i$ was
last replayed (or the start if never). A copy in band $i$ is \emph{synced} if
it was in band $i$ at time $\tau_i$ and has not left since (so it is present in
both $G_t$ and the stored run). The \emph{visible fractional matching} $\xh$
restricts $x$ to edges whose endpoints are both synced copies, and is $0$
elsewhere; write $|\xh|:=\sum_e\xh_e$. Events never touch the stored run
$(x,y)$: a copy that leaves its band remains frozen in $(x,y)$ until its band
is next replayed (only $\xh$ zeroes out its incident edges), and a copy that
enters waits outside $(x,y)$ until that replay. This is why moving a vertex $v$
between bands creates a fresh copy: if $v$ drops from band $10$ to band $5$ and
band $5$ is replayed before band $10$, then $v$ simultaneously appears in the
stored run as an old frozen copy in band $10$ and as a new synced copy in band
$5$; giving each band entry its own copy keeps the two from colliding.

Algorithm~\ref{alg:base} specifies \proc{Update}, \proc{Enter}, \proc{Leave},
and \proc{Replay}. In line~\ref{line:rerun}, band $i$ is rerun by running
\proc{LazyArrive}$(q,N(q))$ on all current copies $q$ of band $i$ in
\emph{some} internal arrival order, where $N(q)$ consists of $q$'s currently
synced neighbours in bands $>i$ together with $q$'s earlier-processed
neighbours in band $i$. (Section~\ref{sec:rerun} implements this rerun without
scanning idle copies, and Sections~\ref{sec:warmup} and~\ref{sec:linear} supply
the replay rule at line~\ref{line:trigger}.)

\begin{algorithm}[ht]
\caption{Base dynamic framework: vertex updates, band events, and replays.}
\label{alg:base}
\small
\begin{algorithmic}[1]
\Procedure{Update}{insert or delete a vertex $v$}
  \State \textbf{if} $v$ is deleted and has a current copy \textbf{then} \Call{Leave}{$v$}
  \State insert or delete $v$ and its edges in the graph \label{line:change}
  \State \textbf{if} $v$ is inserted with at least one edge \textbf{then} \Call{Enter}{$v$}
  \For{each neighbour $u$ of $v$ (before or after the update) whose degree left its band's window, or changed between $0$ and $\ge1$}
    \State \textbf{if} $u$ has a current copy \textbf{then} \Call{Leave}{$u$};
       \ \textbf{if} $\deg(u)\ge1$ \textbf{then} \Call{Enter}{$u$}
       \Comment{$u$ moves band}
  \EndFor
  \State call \proc{Replay} as needed
     \Comment{Corollary~\ref{cor:warmup} or Algorithm~\ref{alg:sweep}} \label{line:trigger}
\EndProcedure
\Procedure{Enter}{$v$}
  \State create a fresh, unsynced copy of $v$ in band $i=\lfloor\log_2\deg(v)\rfloor$;\ \
     $s_i\gets s_i+1$
\EndProcedure
\Procedure{Leave}{$v$}
  \State mark $v$'s current copy unsynced, so $\xh$ becomes $0$ on its edges
     \Comment{stored run $(x,y)$ untouched}
  \State end $v$'s current copy in band $i$;\ \ $s_i\gets s_i+1$
\EndProcedure
\Procedure{Replay}{$j$}
  \State reverse all undo-log entries with tag $\le j$, restoring old values
     \Comment{\textit{undo}} \label{line:undo}
  \State set $\tau_i\gets\text{now}$ and $s_i\gets0$ for all $i\le j$
     \Comment{\textit{sync}: all current copies in bands $\le j$ are now synced} \label{line:reset}
  \State \textbf{for} $i=j,j-1,\dots,0$ \textbf{do} rerun band $i$
     \Comment{\textit{rerun}: Algorithm~\ref{alg:rerun}} \label{line:rerun}
\EndProcedure
\end{algorithmic}
\end{algorithm}

We call the three steps of $\textproc{Replay}(j)$ its \textit{undo,} \textit{sync}, and \textit{rerun} steps.
Two elementary invariants follow immediately from Algorithm~\ref{alg:base}.
First \emph{(adjacency invariance)}, because edges change at
line~\ref{line:change} only at a vertex with no current copy, \emph{for any two
copies currently in bands, while both remain in their bands, whether their
vertices in the graph are adjacent never changes}.
Second, because \proc{Replay}$(j)$ always resets $\tau_i$ for all $i\le j$
together, lower bands are replayed at least as recently as higher bands:
\begin{equation}\label{eq:times}
\tau_{B-1}\ \le\ \tau_{B-2}\ \le\ \dots\ \le\ \tau_0 .
\end{equation}

Because different bands are replayed at different times $\tau_i$, the stored
run $(x,y)$ stitches together arrivals from different points in the past. The
heart of the correctness proof is that $(x,y)$ is nevertheless \emph{always one
exact run of \proc{LazyArrive} on a single explicit graph}---freeze each band
at its own last replay (Figure~\ref{fig:snap}):

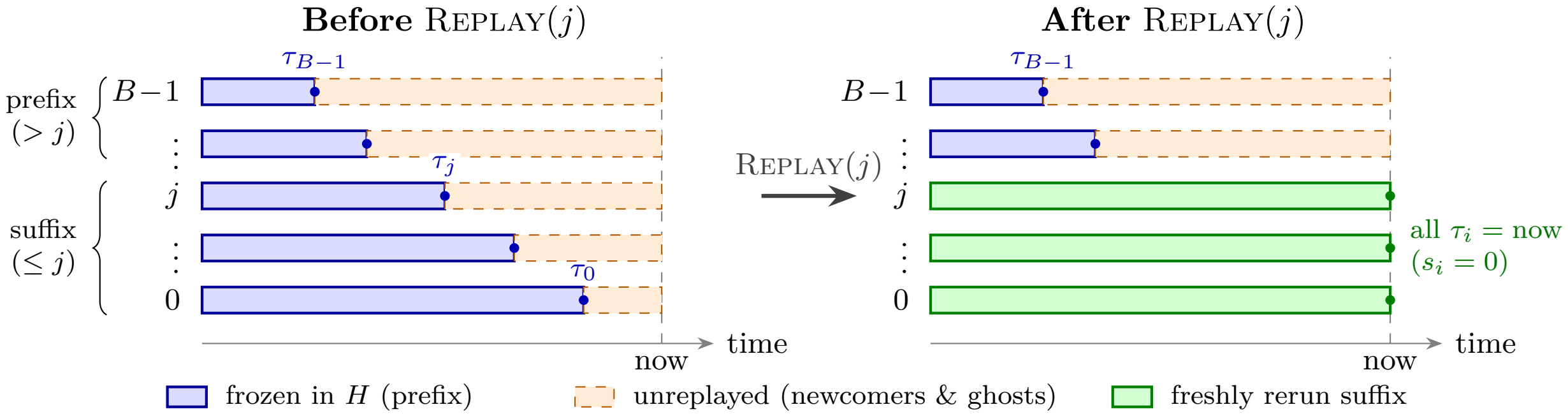
\begin{figure}[ht]
\centering
\begin{tikzpicture}[scale=0.90, font=\small, >=Stealth]
  \begin{scope}
    \node[font=\small] at (2.8, 3.35) {\textbf{Before} \proc{Replay}$(j)$};
    \draw[->, gray] (0, -0.35) -- (5.9, -0.35) node[right, black, font=\footnotesize] {time};
    \draw[dashed, gray] (5.3, -0.35) -- (5.3, 2.95);
    \node[below, font=\footnotesize] at (5.3, -0.35) {now};

    \foreach \y/\lbl/\tx in {
      2.55/{$B\!-\!1$}/1.3,
      1.95/{$\vdots$}/1.9,
      1.35/{$j$}/2.8,
      0.75/{$\vdots$}/3.6,
      0.15/{$0$}/4.4
    }{
      \node[left, font=\footnotesize] at (-0.1, \y) {\lbl};
      \fill[blue!14] (0, \y-0.15) rectangle (\tx, \y+0.15);
      \draw[blue!60!black, thick] (0, \y-0.15) rectangle (\tx, \y+0.15);
      \fill[orange!16] (\tx, \y-0.15) rectangle (5.3, \y+0.15);
      \draw[orange!70!black, dashed] (\tx, \y-0.15) rectangle (5.3, \y+0.15);
      \fill[blue!70!black] (\tx, \y) circle (1.6pt);
    }
    \node[above, font=\scriptsize, blue!70!black, inner sep=1pt] at (1.3, 2.74) {$\tau_{B-1}$};
    \node[above, font=\scriptsize, blue!70!black, fill=white, inner sep=0.8pt] at (2.8, 1.54) {$\tau_j$};
    \node[above, font=\scriptsize, blue!70!black, fill=white, inner sep=0.8pt] at (4.4, 0.34) {$\tau_0$};

    \draw[decorate, decoration={brace, amplitude=4pt, mirror}] (-1.10, 2.72) -- (-1.10, 1.78)
      node[midway, left=5pt, font=\scriptsize, align=right] {prefix\\($>j$)};
    \draw[decorate, decoration={brace, amplitude=4pt, mirror}] (-1.10, 1.52) -- (-1.10, -0.02)
      node[midway, left=5pt, font=\scriptsize, align=right] {suffix\\($\le j$)};
  \end{scope}

  \draw[->, very thick, black!75] (6.45, 1.35) -- (7.55, 1.35)
    node[midway, above, font=\footnotesize] {\proc{Replay}$(j)$};

  \begin{scope}[xshift=8.4cm]
    \node[font=\small] at (2.8, 3.35) {\textbf{After} \proc{Replay}$(j)$};
    \draw[->, gray] (0, -0.35) -- (5.9, -0.35) node[right, black, font=\footnotesize] {time};
    \draw[dashed, gray] (5.3, -0.35) -- (5.3, 2.95);
    \node[below, font=\footnotesize] at (5.3, -0.35) {now};

    \foreach \y/\lbl/\tx in {
      2.55/{$B\!-\!1$}/1.3,
      1.95/{$\vdots$}/1.9
    }{
      \node[left, font=\footnotesize] at (-0.1, \y) {\lbl};
      \fill[blue!14] (0, \y-0.15) rectangle (\tx, \y+0.15);
      \draw[blue!60!black, thick] (0, \y-0.15) rectangle (\tx, \y+0.15);
      \fill[orange!16] (\tx, \y-0.15) rectangle (5.3, \y+0.15);
      \draw[orange!70!black, dashed] (\tx, \y-0.15) rectangle (5.3, \y+0.15);
      \fill[blue!70!black] (\tx, \y) circle (1.6pt);
    }
    \foreach \y/\lbl in {
      1.35/{$j$},
      0.75/{$\vdots$},
      0.15/{$0$}
    }{
      \node[left, font=\footnotesize] at (-0.1, \y) {\lbl};
      \fill[green!18] (0, \y-0.15) rectangle (5.3, \y+0.15);
      \draw[green!50!black, thick] (0, \y-0.15) rectangle (5.3, \y+0.15);
      \fill[green!50!black] (5.3, \y) circle (1.6pt);
    }
    \node[above, font=\scriptsize, blue!70!black, inner sep=1pt] at (1.3, 2.74) {$\tau_{B-1}$};
    \node[right, font=\scriptsize, green!45!black, align=left] at (5.38, 0.75) {all $\tau_i=\text{now}$\\($s_i=0$)};
  \end{scope}

  \fill[blue!14] (-0.4, -1.08) rectangle (0.05, -0.85);
  \draw[blue!60!black, thick] (-0.4, -1.08) rectangle (0.05, -0.85);
  \node[right, font=\scriptsize] at (0.12, -0.965) {frozen in $H$ (prefix)};

  \fill[orange!16] (4.3, -1.08) rectangle (4.75, -0.85);
  \draw[orange!70!black, dashed] (4.3, -1.08) rectangle (4.75, -0.85);
  \node[right, font=\scriptsize] at (4.82, -0.965) {unreplayed (newcomers \& ghosts)};

  \fill[green!18] (10.5, -1.08) rectangle (10.95, -0.85);
  \draw[green!50!black, thick] (10.5, -1.08) rectangle (10.95, -0.85);
  \node[right, font=\scriptsize] at (11.02, -0.965) {freshly rerun suffix};
\end{tikzpicture}
\caption{The snapshot graph $H$ before and after \proc{Replay}$(j)$. Each band $i$ is frozen at its own last replay time $\tau_i$, with $\tau_{B-1}\le\dots\le\tau_0$. \proc{Replay}$(j)$ leaves the prefix (bands $>j$) untouched, undoes bands $\le j$, and reruns them at the current time, clearing all unreplayed entries and departures in bands $\le j$ (called \emph{newcomers} and \emph{ghosts} below).}
\label{fig:snap}
\end{figure}

\begin{definition}[Snapshot graph]\label{def:snap}
In the \emph{snapshot graph} $H$, the vertices of $H$ in band $i$ are the
copies that were in band $i$ at time $\tau_i$. Two vertices $q$ (in band $i$)
and $p$ (in band $j\ge i$) of $H$ are adjacent if $p$ had not left band $j$ by
time $\tau_i$ and their underlying vertices were adjacent in the graph at time
$\tau_i$. Vertices of $H$ are ordered by decreasing band index, and within band
$i$ in the arrival order used at time $\tau_i$.
\end{definition}

Outside \proc{Replay}, neither $H$ nor $(x,y)$ changes.

\begin{lemma}[One honest run]\label{lem:onerun}
At every moment outside \proc{Replay}, $(x,y)$ is the final result of
\proc{LazyArrive} on the snapshot graph $H$ in the arrival order of
Definition~\ref{def:snap}, and the undo log holds the overwritten entries of
that run in arrival order.
\end{lemma}

\begin{proof}
We proceed by induction. Initially $H$, $(x,y)$, and the log are empty. Suppose the claim holds before a
call \proc{Replay}$(j)$, and write $H_{\mathrm{old}},H_{\mathrm{new}}$ for the
snapshot graphs before and after the call. Call the vertices of $H$ in bands
$>j$ the \emph{prefix}.
\begin{enumerate}
\item \emph{The prefix is identical in $H_{\mathrm{old}}$ and $H_{\mathrm{new}}$.}
The call updates $\tau_i$ only for $i\le j$. For every band index $h>j$, its
vertices in $H$, internal order, and edges to bands $\ge h$ depend only on the
history up to $\tau_h$, which is unchanged.
\item \emph{Undo restores the post-prefix run.} In $H_{\mathrm{old}}$, bands
$\le j$ arrived after the prefix, so their log entries (tags $\le j$) form the
final suffix of the undo log. Reversing them restores every $y_p$ in the prefix
to its post-prefix value and resets all numbers on bands $\le j$ to $0$. By
determinism and locality of \proc{LazyArrive}, this is also $(x,y)$ on
$H_{\mathrm{new}}$ after its prefix.
\item \emph{Rerunning executes the suffix of $H_{\mathrm{new}}$.} In the sync step, $\tau_i$ becomes now for all $i\le j$, so the vertices
of $H_{\mathrm{new}}$ in band $i\le j$ are the current copies in band $i$.
A copy $p$ in band $h>i$ was in band $h$ at $\tau_h$ and has not left by now if
and only if $p$ is currently synced. Hence, in $H_{\mathrm{new}}$, the earlier
neighbours of a copy $q$ in band $i$ are precisely the set $N(q)$ passed to
\proc{LazyArrive}, so rerunning bands $j,\dots,0$ produces the exact final
$(x,y)$ and undo log for $H_{\mathrm{new}}$. \qedhere
\end{enumerate}
\end{proof}

A current copy in band $i$ that entered after $\tau_i$ is a \emph{newcomer}
(present in $G_t$, absent from $H$), and a vertex of $H$ in band $i$ that left
after $\tau_i$ is a \emph{ghost} (present in $H$, absent from $G_t$). Write
$b$ for the number of newcomers and $g$ for the number of ghosts at the end of
update $t$. (Note that edges recorded at different times via ghosts can close
odd cycles in $H$ even when every $G_t$ is bipartite, which is why
Theorem~\ref{thm:lazy} is stated for general graphs.)

\begin{lemma}[Snapshot graph versus current graph]\label{lem:hvsgt}
\leavevmode
\begin{enumerate}[label=(\alph*)]
\item Outside \proc{Replay}, deleting ghosts from $H$ and newcomers from $G_t$
yields the same induced graph on synced copies (omitting isolated vertices):
two synced copies are adjacent in $H$ if and only if their underlying vertices
are adjacent in the current graph.
\end{enumerate}
Moreover, at the end of every update $t$:
\begin{enumerate}[label=(\alph*),resume]
\item $\xh$ is a fractional matching of $G_t$ (identifying synced copies with
their distinct vertices of $G_t$);
\item $\mu(H)\ge\mu_t-b$ and $|\xh|\ge|x|-g$;
\item $g+b\le\sum_i s_i$.
\end{enumerate}
In particular, if $|x|\ge\alpha\,\mu(H)$ ($\alpha\in[0,1]$) and
$\sum_i s_i\le\lambda\,|x|$ with $\lambda\in[0,1]$, then
$|\xh|\ge(1-\lambda)\,\alpha\,\mu_t$.
\end{lemma}

\begin{proof}
(a) Let $p,q$ be synced copies, with $q$ in the lower (or equal) band $i$ and
$p$ in band $j\ge i$. Because both are synced, $q$ has been in band $i$ since
$\tau_i$, and $p$ has been in band $j$ since $\tau_j\le\tau_i$ and has not left
by now (hence not by $\tau_i$). Thus $p,q$ are vertices of $H$, and by
adjacency invariance their underlying vertices are adjacent now if and only if
they were adjacent at $\tau_i$, which is the definition of edge $pq$ in $H$.

(b) By Lemma~\ref{lem:onerun} and Theorem~\ref{thm:lazy}(a), $x$ is a
fractional matching of $H$, and $0\le\xh\le x$. Every edge with $\xh_e>0$ joins
two synced copies in $H$, hence joins two distinct adjacent vertices of $G_t$ by
part~(a).

(c) Deleting the $b$ newcomers from a maximum matching of $G_t$ leaves a
matching on synced copies, hence a matching of $H$ by part~(a), so
$\mu(H)\ge\mu_t-b$. Zeroing out edges at the $g$ ghosts drops $|x|$ by at most
$1$ per ghost since $x(v)\le1$.

(d) Every newcomer entered its band $i$ after $\tau_i$, and every ghost left
its band $i$ after $\tau_i$; these are distinct events counted in $s_i$ since
$s_i$ was zeroed at $\tau_i$.

For the final bound, $g+b\le\lambda|x|$ gives $-g\ge-\lambda|x|+b$, so using
part~(c) and $(1-\lambda)\alpha\le1$,
\[
|\xh|\ \ge\ |x|-g\ \ge\ (1-\lambda)|x|+b\ \ge\
(1-\lambda)\,\alpha(\mu_t-b)+b\ \ge\
(1-\lambda)\,\alpha\,\mu_t. \qedhere
\]
\end{proof}

%% file: 4.FastRerun.tex
\section{Fast two-phase reruns and an \texorpdfstring{$O(U+K\log n)$}{O(U + K log n)} algorithm}\label{sec:rerun}

\subsection{Two-phase rerun of a band}\label{sec:twophase}

Section~\ref{sec:bb} showed that a replay can afford to pay only for its
\emph{active} arrivals. This subsection reruns a single band at that price. The
procedure \proc{RerunBand}$(i)$, which \proc{Replay}$(j)$ calls for
$i=j,j-1,\dots,0$ (rerun step of Algorithm~\ref{alg:base}), must
produce an exact run of \proc{LazyArrive} on band $i$ while touching only the
active arrivals and the edges at them. We first describe the procedure and
prove it correct (Lemma~\ref{lem:reruncorrect}); only afterwards do we turn to
its data structures and its running time (Lemma~\ref{lem:reruncost}).

\paragraph{Where an active arrival can come from.}
When \proc{RerunBand}$(i)$ begins, the arrivals of bands $\le i$ have been
undone and those of bands $>i$ are in place, so $(x,y)$ is the stored run as it
stood right after bands $>i$ finished. By Theorem~\ref{thm:lazy}(e), an arrival
$q$ in band $i$ is active only if it has an unsaturated earlier neighbour, and
such a neighbour lies either in a higher band or in band $i$ itself.
Accordingly we single out two sets of copies, one for each case:
\begin{itemize}
\item the \emph{sources} $A_i$: the synced copies in bands $>i$ that are
unsaturated when \proc{RerunBand}$(i)$ begins and have a current neighbour in
band $i$;
\item the \emph{internal copies} $Q_i$: the current copies in band $i$ that
have at least one neighbour in band $i$.
\end{itemize}
Since saturated copies stay saturated, a copy of band $i$ can have an active
arrival only if it is a neighbour of a source or is itself an internal copy.
The rerun therefore looks nowhere else.

\begin{figure}[ht]
\centering
\begin{tikzpicture}[scale=0.95, font=\small, >=Stealth]
  \draw[rounded corners=4pt, gray!70, fill=gray!5] (0, 2.3) rectangle (11.4, 3.7);
  \node[above right, font=\footnotesize\bfseries, gray!80!black] at (0.1, 3.7) {Higher bands ($>i$)};

  \draw[rounded corners=3pt, blue!60!black, fill=blue!12, thick] (0.4, 2.55) rectangle (4.8, 3.45);
  \node[font=\footnotesize\bfseries, blue!65!black] at (2.6, 3.22) {$A_i$ (synced, unsaturated)};
  \foreach \x in {1.1, 2.3, 3.5} {
    \fill[blue!70!black] (\x, 2.82) circle (3pt);
  }
  \node[font=\scriptsize, blue!70!black] at (4.25, 2.82) {$\dots$};

  \draw[rounded corners=3pt, gray!70, fill=gray!18, dashed] (5.4, 2.55) rectangle (11.0, 3.45);
  \node[font=\footnotesize, gray!70!black] at (8.2, 3.22) {already saturated (invisible)};
  \foreach \x in {6.3, 7.6, 9.0, 10.2} {
    \fill[gray!70] (\x, 2.82) circle (3pt);
  }

  \draw[rounded corners=4pt, gray!70, fill=gray!5] (0, 0.0) rectangle (11.4, 1.55);
  \node[below right, font=\footnotesize\bfseries, gray!80!black] at (0.1, 0.0) {Band $i$ (being rerun)};

  \draw[rounded corners=3pt, blue!60!black, fill=blue!8] (0.35, 0.25) rectangle (4.05, 1.3);
  \node[font=\footnotesize\bfseries, blue!65!black] at (2.2, 0.48) {Phase 1 (active)};
  \fill[blue!70!black] (1.0, 0.95) circle (3pt);
  \fill[blue!70!black] (2.2, 0.95) circle (3pt);
  \fill[blue!70!black] (3.35, 0.95) circle (3pt);

  \draw[rounded corners=3pt, teal!70!black, fill=teal!10] (4.35, 0.25) rectangle (8.45, 1.3);
  \node[font=\footnotesize\bfseries, teal!70!black] at (6.4, 0.48) {Phase 2 ($Q_i$, internal)};
  \fill[teal!70!black] (5.2, 0.95) circle (3pt);
  \fill[teal!70!black] (6.4, 0.95) circle (3pt);
  \fill[teal!70!black] (7.6, 0.95) circle (3pt);
  \draw[teal!70!black, thick] (5.2, 0.95) -- (6.4, 0.95) -- (7.6, 0.95);
  \draw[teal!70!black, thick] (3.35, 0.95) -- (5.2, 0.95);

  \draw[rounded corners=3pt, gray!60, fill=gray!14, dashed] (8.75, 0.25) rectangle (11.05, 1.3);
  \node[font=\footnotesize, gray!70!black] at (9.9, 0.48) {skipped (idle)};
  \fill[gray!65] (9.35, 0.95) circle (3pt);
  \fill[gray!65] (10.45, 0.95) circle (3pt);

  \draw[->, blue!70!black, thick] (1.1, 2.72) -- (1.0, 1.07);
  \draw[->, blue!70!black, thick] (2.3, 2.72) -- (2.2, 1.07);
  \draw[->, blue!70!black, thick] (3.5, 2.72) -- (3.35, 1.07);
  \draw[->, blue!70!black, thick] (2.3, 2.72) -- (1.1, 1.07);

  \draw[gray!60, dotted, thick] (6.3, 2.72) -- (5.2, 1.07);
  \draw[gray!60, dotted, thick] (7.6, 2.72) -- (6.4, 1.07);
  \draw[gray!60, dotted, thick] (9.0, 2.72) -- (9.35, 1.07);
  \draw[gray!60, dotted, thick] (10.2, 2.72) -- (10.45, 1.07);
\end{tikzpicture}
\caption{Two-phase rerun \proc{RerunBand}$(i)$. Phase~1 finds band-$i$ copies with an unsaturated higher-band neighbour by scanning from $A_i$. Once Phase~1 finishes, all remaining unvisited copies have only saturated higher-band neighbours (dotted, invisible), so Phase~2 needs only internal band-$i$ edges ($Q_i$), and copies outside $Q_i$ are skipped without being touched.}
\label{fig:rerun}
\end{figure}
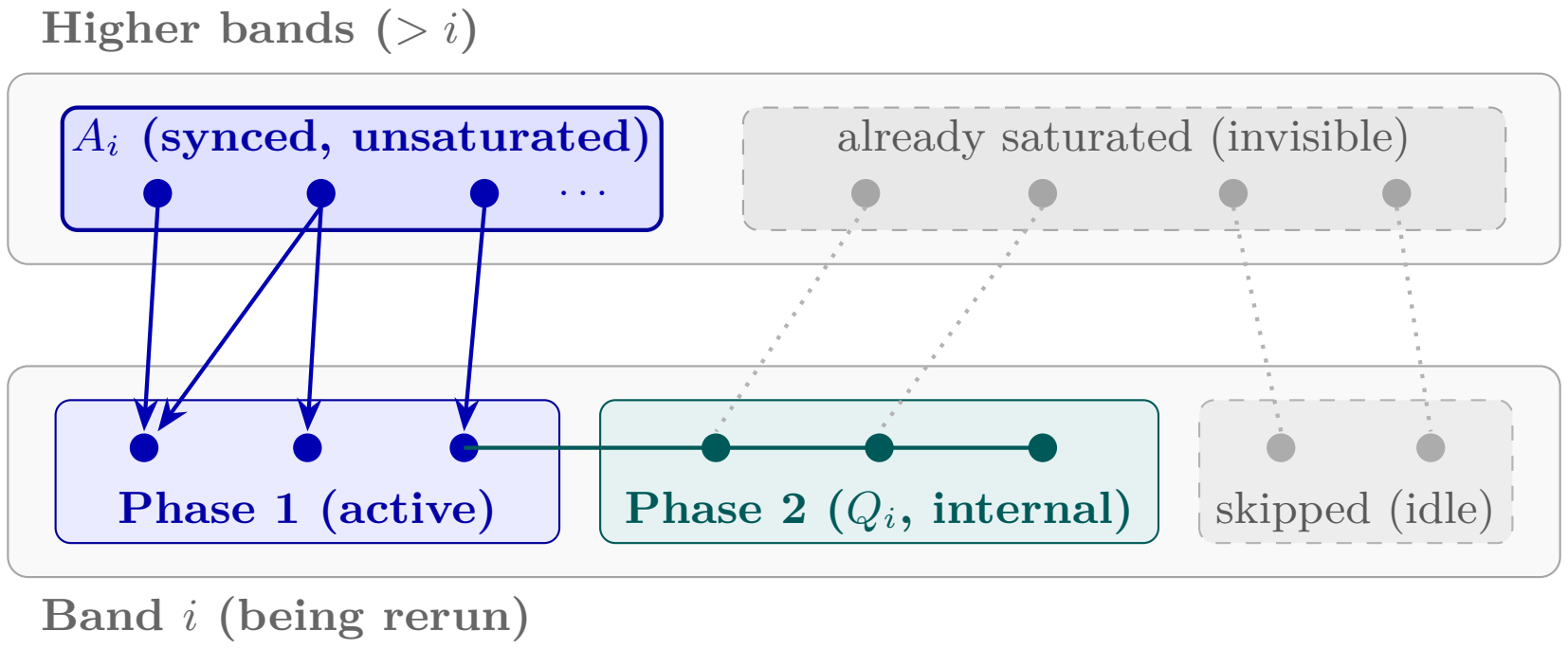

\paragraph{The two phases.}
Algorithm~\ref{alg:base} leaves the arrival order inside band $i$ free, and
\proc{RerunBand}$(i)$ chooses it as it goes: to \emph{visit} a copy $q$ of band
$i$ means to append $q$ to band $i$'s arrival order and to run
\proc{LazyArrive} on it. Recall from Section~\ref{sec:snapgraph} that the
earlier neighbours $N(q)$ of $q$ are its synced neighbours in bands $>i$
together with its already-visited neighbours in band $i$; write
$N_{\rm in}(q)\subseteq N(q)$ for the latter.
\begin{itemize}
\item \emph{Phase~1 (from the sources).} For each source $p\in A_i$ in turn,
go through the neighbours $q$ of $p$ in band $i$ and visit each unvisited one
with \proc{LazyArrive}$(q,N(q))$, stopping as soon as $p$ becomes saturated.
Every such call is active, because $p\in N(q)$ is unsaturated when it is made.
\item \emph{Phase~2 (inside the band).} For each internal copy $q\in Q_i$
that is still unvisited, visit $q$ with \proc{LazyArrive}$(q,N_{\rm in}(q))$.
The higher-band neighbours of $q$ are omitted, so Phase~2 only ever reads
edges internal to band $i$.
\end{itemize}
Copies visited in neither phase are \emph{skipped}: they are never touched,
and count as arriving after all visited copies.
Algorithm~\ref{alg:rerun} and Figure~\ref{fig:rerun} summarise the procedure.
The last line of Algorithm~\ref{alg:rerun} records a number $C_i$, the
\emph{rerun cost}, which plays no role in correctness; we define it when we
bound the running time, in~\eqref{eq:reruncost} below.

\begin{algorithm}[ht]
\caption{\proc{RerunBand}$(i)$: fast two-phase rerun of band $i$ inside \proc{Replay}.}
\label{alg:rerun}
\small
\begin{algorithmic}[1]
\Procedure{RerunBand}{$i$}
  \For{each $p$ in the list $A_i$} \Comment{phase 1: from higher bands}
     \label{line:phase1}
    \For{each neighbour $q$ of $p$ in band $i$, as long as $p$ is unsaturated}
       \label{line:scan}
      \State \textbf{if} $q$ is not visited \textbf{then} visit $q$:\ \ \Call{LazyArrive}{$q,N(q)$}
    \EndFor
  \EndFor
  \For{each $q$ on the list $Q_i$ that is not visited} \Comment{phase 2: inside band $i$}
     \label{line:phase2}
    \State visit $q$:\ \ \Call{LazyArrive}{$q,N_{\rm in}(q)$}
  \EndFor
  \State $C_i\gets 2^i(\pi_i+\zeta_i)$
     \Comment{$\pi_i$ active calls, $\zeta_i$ newly saturated copies}
\EndProcedure
\Statex \textit{\proc{LazyArrive} logs every overwritten number and saturation with tag $i$.}
\end{algorithmic}
\end{algorithm}

Omitting the higher-band neighbours in Phase~2, and skipping copies
altogether, are both justified by a single fact about the moment Phase~1 ends.
\begin{quote}
\textbf{Invariant (P).} \emph{At the end of Phase~1, every unvisited copy of
band $i$ has only saturated synced neighbours in higher bands.}
\end{quote}
Indeed, let $q$ be an unvisited copy and $p$ a synced neighbour of $q$ in a
higher band. If $p$ was unsaturated when the rerun began, then $p$ is a source
by the definition of $A_i$, and Phase~1 went through the neighbours of $p$. It
did not reach $q$, so it stopped early, which it does only when $p$ becomes
saturated. Saturated copies stay saturated, so Invariant~(P) continues to hold
throughout Phase~2.

\begin{lemma}[Correctness of \proc{RerunBand}]\label{lem:reruncorrect}
Running \proc{RerunBand}$(i)$ for $i=j,j-1,\dots,0$ in
\proc{Replay}$(j)$ produces the exact $(x,y)$ and undo log of
\proc{LazyArrive} on bands $j,\dots,0$, where the arrival order inside each
band is: visited copies in visit order, then skipped copies in arbitrary
order.
\end{lemma}

\begin{proof}
Fix a band $i$. Each Phase~1 call invokes \proc{LazyArrive}$(q,N(q))$
directly. For a copy $q$ visited in Phase~2, the set
$N(q)\setminus N_{\rm in}(q)$ consists of the synced neighbours of $q$ in
higher bands, which are all saturated by Invariant~(P). 
Hence $N(q)\setminus\mathrm{Sat}\subseteq N_{\rm in}(q)\subseteq N(q)$, so
$N_{\rm in}(q)\setminus\mathrm{Sat}=N(q)\setminus\mathrm{Sat}$. Applying
invisibility (Theorem~\ref{thm:lazy}(e)) twice,
\proc{LazyArrive}$(q,N_{\rm in}(q))$,
\proc{LazyArrive}$(q,N(q)\setminus\mathrm{Sat})$ and
\proc{LazyArrive}$(q,N(q))$ all make the same changes to $(x,y)$, in the same
order, and therefore push the same undo records.
Finally, a skipped copy $q$ has no
neighbour in band $i$, since $q\notin Q_i$, and only saturated neighbours in
higher bands, by Invariant~(P). So wherever $q$ is placed at the end of band
$i$, its arrival is idle and writes nothing.
\end{proof}

\paragraph{Implementation.}
It remains to supply the sets $A_i$ and $Q_i$ as lists, and to make every step
of Algorithm~\ref{alg:rerun} cost $O(1)$ per edge it touches. Both lists are
kept up to date at all times, not only during reruns, so that a rerun never has
to search for its sources or its internal copies. $Q_i$ only concerns the current state of the graph. The set $A_i$, however, was defined through saturation
\emph{at the moment \proc{RerunBand}$(i)$ begins}, so between reruns we
maintain it by a rule that makes sense at every moment. Each copy $p$ records
which band's arrival saturated it (if any), and a copy $p$ in a band $j>i$ is
on the list $A_i$ if and only if
\begin{quote}
$p$ is synced, has a current neighbour in band $i$, and was not saturated by
an arrival in a band $>i$.
\end{quote}
This list is the set of sources whenever it is used. Indeed, when
\proc{RerunBand}$(i)$ begins, all arrivals in bands $\le i$ have been undone,
so a higher-band copy is saturated if and only if an arrival in a band $>i$
saturated it. Moreover, the saturations that occur during
\proc{RerunBand}$(i)$ are caused by arrivals in band $i$; they change only the
lists $A_0,\dots,A_{i-1}$, so the list $A_i$ stays fixed while Phase~1 iterates
over it.

Membership in $A_i$ is an $O(1)$-time check, and for a copy $p$ in band $j$
the lists are updated in:
\begin{itemize}
\item $O(1)$ time on $A_i$ when $p$ gains its first or loses its last neighbour
in band $i$;
\item $O(j+1)$ time on $A_0,\dots,A_{j-1}$ when $p$ becomes synced 
or leaves band $j$ ($O(1)$ operation cost for a doubly-linked list given a pointer to the item);
\item $O(h+1)$ time on $A_0,\dots,A_{h-1}$ when an arrival in band $h$
saturates $p$ (removing $p$ and logging the saturation with tag $h$), and
$O(h+1)$ time when undoing that arrival (clearing $p$'s saturation band and
restoring $p$ where it still belongs).
\end{itemize}
The remaining data structures are routine. The quantities kept once per
band, namely the counter $s_i$, the replay time $\tau_i$, the rerun cost $C_i$,
and the heads of the lists $A_i$, $Q_i$ and of the newcomer list below, are
stored in arrays of length $B$. Initialising these arrays takes
$O(B)=O(\log n)$ time, once, before the first update. This is the
preprocessing of Theorem~\ref{thm:main}, and the source of the additive
$\log n$ in our running times.
\begin{itemize}
\item \emph{Undo stack.} The undo log is a stack of
$(\text{entry},\text{old value},\text{tag}\,i)$ records; reversing the suffix
with tag $\le j$ simply pops entries from the top while $\text{tag}\le j$.
\item \emph{Neighbour lists.} Each current copy $u$ in band $j$ keeps doubly
linked lists of its neighbours (that currently have copies): an array of $j$
lists for bands $0,\dots,j-1$, one list for band $j$, and one consolidated list
for bands $>j$. Creating or ending a copy of degree $d$ in band $j$ updates these lists and
$Q_j$ in $O(d+j+1)$ time: $O(j+1)$ to set up or discard the array, and $O(1)$
per edge, each edge storing pointers to its two list entries so that removal
needs no search.
\item \emph{Newcomer lists and synced-test.} Each band $i$ keeps a doubly
linked list of its newcomers, which is emptied at the sync step. Timestamps that record the creation time of each copy
come from a global counter that is incremented at every copy creation and at
every sync step.
A copy in band $i$ is synced if and only if
it has not left and its timestamp is smaller than $\tau_i$, which is an $O(1)$
test. The same counter value serves as the copy's id, by which
\proc{LazyArrive} breaks ties.
\item \emph{Visited-test.} Each call of \proc{RerunBand} takes a fresh id from
a counter and writes it into every copy it visits. A copy has been visited in
the current rerun if and only if it carries the current id, an $O(1)$ test,
and no flags need to be cleared between reruns.
\item \emph{Edge pointers to $x$.} Each current graph edge holds a pointer to
the stored $x_e$-record of its endpoints' current copies (cleared when either
copy leaves or is undone, while ghost copy and edge records remain allocated
until the undo log pops their last entry).
\item \emph{Total weight $|x|$.} Updated in $O(1)$ time whenever
\proc{LazyArrive} writes $x_{pq}$ or undo zeroes $x_{pq}$.
\end{itemize}

\paragraph{Cost.}
A rerun should cost no more than the progress it makes, and two kinds of
progress turn out to pay for everything. When \proc{RerunBand}$(i)$ finishes,
let $\pi_i$ be the number of its active calls and $\zeta_i$ the number of
copies that became saturated during it (whether an earlier neighbour raised to
$1$ or the arriving copy $q$ itself if $y_q=1$). The active calls pay for
Phase~1, all of whose calls are active. Phase~2 reads the edges internal to
band $i$, and for these the saturations are needed as well:
\begin{quote}
\textbf{Observation (E).} \emph{Every edge internal to band $i$ has a later
endpoint whose arrival is active, or an earlier endpoint that became saturated
during this rerun.}
\end{quote}
Indeed, both endpoints of an internal edge $qq'$ are internal copies, so both
are visited; say $q$ before $q'$. If the arrival of $q'$ is idle, then all
its earlier neighbours are saturated, and $q$ is one of them. Since $q$ began
the rerun of band $i$ with $y_q=0$, it became saturated during this rerun.

So every internal edge can be charged to an active call or to a saturation,
which is why the cost counts both. A copy of band $i$ has fewer than $2^{i+2}$
neighbours by~\ref{W:deg}, so each unit of $\pi_i$ or $\zeta_i$ is charged for
at most that many edges, and we define band $i$'s \emph{rerun cost} as
\begin{equation}\label{eq:reruncost}
C_i\ :=\ 2^i(\pi_i+\zeta_i),
\qquad\text{and write}\qquad
\Cle j\ :=\ \sum_{i\le j}C_i .
\end{equation}

\begin{lemma}[Cost of \proc{RerunBand}]\label{lem:reruncost}
\proc{RerunBand}$(i)$ takes $O(C_i+1)$ time and pushes $O(C_i)$ undo-log
entries. Undoing band $i$'s last rerun later takes $O(C_i)$ time.
\end{lemma}

\begin{proof}
By~\ref{W:deg}, every copy $q$ in band $i$ has $\deg(q)+1\le2^{i+2}$. Let
$V_1$ be the set of copies visited in Phase~1; every Phase~1 call is active, so
$|V_1|\le\pi_i$ and $\sum_{q\in V_1}(\deg(q)+1)\le2^{i+2}\pi_i$. Every
neighbour inspected at line~\ref{line:scan} lies in $V_1$ (either already
visited in Phase~1 or visited immediately), and every $p\in A_i$ has at least
one neighbour in $V_1$ (when its turn arrives at line~\ref{line:phase1}, it is
either still unsaturated and inspects a neighbour in $V_1$, or was already
saturated by an earlier Phase~1 visit $q\in V_1$, which requires $p\in N(q)$).
Thus $|A_i|$, the number of line~\ref{line:scan} iterations, and the cost of
building $N(q)$ and calling \proc{LazyArrive} across Phase~1 are all bounded by
$O\bigl(\sum_{q\in V_1}(\deg(q)+1)\bigr)=O(2^{i+2}\pi_i)$.

In Phase~2, scanning $q\in Q_i$ and its band-$i$ list takes
$O(\deg_i(q)+1)$ time, where $\deg_i(q)$ is the number of neighbours of $q$ in
band $i$. Since $\deg_i(q)\ge1$ on $Q_i$, these costs sum to
$O(I_i)$, where $I_i$ is the number of edges internal to band $i$. By
Observation~(E), each internal edge $qq'$ with $q$ visited before $q'$ can be
charged to the active arrival of $q'$ or to the saturation of $q$. This
charges each copy at most $\deg_i<2^{i+2}$ times, so
$I_i\le2^{i+2}(\pi_i+\zeta_i)$.

Finally, updating $A_0,\dots,A_{i-1}$ on the $\zeta_i$ saturations costs
$O((i+1)\zeta_i)\le O(2^i\zeta_i)$. Summing all parts bounds the rerun time by
$O(2^i(\pi_i+\zeta_i)+1)=O(C_i+1)$. Every log push occurs inside these steps,
and when $C_i=0$ we have $\pi_i=\zeta_i=0$, so $|A_i|=I_i=0$ by the bounds just
proved, hence $A_i=Q_i=\emptyset$ and nothing is logged. Undoing band $i$'s
rerun later pops $O(C_i)$ numeric entries at $O(1)$ each plus $\zeta_i$
saturation entries at $O(i+1)$ each, totalling $O(C_i)$ time.
\end{proof}

\subsection{Paying for replays and the \texorpdfstring{$O(U+K\log n)$}{O(U + K log n)} warm-up}\label{sec:warmup}

Section~\ref{sec:twophase} priced a single rerun; we now add up the whole
running time. Apart from $O(1)$ overhead per update, the algorithm does two
kinds of work: it handles events (\proc{Enter} and \proc{Leave}), and it
replays. Events are cheap for a simple reason. Replays are affordable only if
they are triggered at the right moments, and the main result of this subsection,
Lemma~\ref{lem:payreplays}, says which moments are right. The warm-up algorithm
below (Corollary~\ref{cor:warmup}) and the linear-time algorithm of
Section~\ref{sec:linear} are then two choices of trigger.

\paragraph{Events.}
Handling all events takes $O(K)$ time in total. Indeed, when a copy enters or
leaves band $j$, its vertex has degree at most $2^{j+2}$, so updating its
neighbour lists, the lists $A_i$ and $Q_j$, and zeroing $\xh$ on its synced
neighbours (which are current graph neighbours by Lemma~\ref{lem:hvsgt}(a))
takes $O(2^j)$ time. This is proportional to the weight $2^j$ of the event, and
the total weight of all events is at most $40K$ by Lemma~\ref{lem:weight}.

\paragraph{How large is a rerun cost?}
We shall need one bound on the costs $C_i$ themselves. At every moment outside
\proc{Replay}, 
\begin{equation}\label{eq:costsize}
\sum_i(\pi_i+\zeta_i)\ \le\ 21\,|x|,
\qquad\text{and hence}\qquad
\Cle j\ =\ \sum_{i\le j}2^i(\pi_i+\zeta_i)\ \le\ 21\cdot2^j\,|x|
\quad\text{for every }j.
\end{equation}
Indeed, by Lemma~\ref{lem:onerun} the stored $(x,y)$ is one run of
\proc{LazyArrive} on the snapshot graph $H$, and by
Lemma~\ref{lem:reruncorrect} the last reruns of the bands are exactly the
pieces of that run. So $\pi_i$ counts the active arrivals of band $i$ in the
run, and $\zeta_i$ counts the copies that the arrivals of band $i$ saturated.
Summed over all bands, these are the active arrivals and the saturated
vertices of a single run, of which there are at most $19|x|$ and $2|x|$ by
Lemma~\ref{lem:active}. The second bound follows from $2^i\le2^j$ for
$i\le j$.

\paragraph{When can a replay be afforded?}
A call \proc{Replay}$(j)$ undoes the reruns of bands $\le j$ and builds them
again, so by Lemma~\ref{lem:reruncost} it costs about $\Cle j$. The only
resource we can charge this to is, again, the weight of events. Suppose $s_j$
events of band $j$ are pending when \proc{Replay}$(j)$ is called, and we charge
each of them $1/c$ times its weight $2^j$, for a constant $c\le1$ of our
choice. Together they supply $s_j2^j/c$, which covers the replay provided that
\[
\frac{s_j2^j}{c} \geq \Cle j \iff s_j\ \ge\ \frac{c\,\Cle j}{2^j}.
\]
The replay then zeroes $s_j$, so no event is charged twice, and
Lemma~\ref{lem:weight} bounds the total by $O(K/c)$. This is the condition we
impose on every replay.

There is one subtlety. A trigger can only consult the cost $\Cle j$ that the
\emph{previous} reruns recorded, and this old cost is what the pending events
pay for. The reruns that the replay builds run on a different set of copies:
the newcomers of bands $\le j$ now arrive for the first time, and the ghosts
of these bands are gone. Either change can turn idle arrivals into active ones
and saturate new copies, so the new counts $\pi_i$ and $\zeta_i$, and with
them the new cost, are not controlled by the old cost. We therefore never ask
a replay to pay for what it builds. Instead, the building cost of each rerun is paid at the
moment that rerun is \emph{undone}, by the replay that undoes it; at that
moment it is part of that replay's old cost. The reruns that are never undone
are paid for separately. The following lemma carefully proves the expected $O(K/c)$ bound.

\begin{lemma}[Paying for replays]\label{lem:payreplays}
Fix $c\in(0,1]$, and suppose every call \proc{Replay}$(j)$ is made only when
\[
s_j\ \ge\ \max\Bigl(1,\ \frac{c\,\Cle j}{2^j}\Bigr),
\]
where $s_j$ and $\Cle j$ are the values just before the call. Then all replays
together take $O(K/c)$ time. This remains true if each call \proc{Replay}$(j)$
does $O(j+1)$ additional bookkeeping.
\end{lemma}

The requirement $s_j\ge1$ lets a pending event pay for the $O(j+1)$ overhead of
the call even when $\Cle j=0$.

\begin{proof}
For a call \proc{Replay}$(j)$, write $\Cle j^{\mathrm{old}}$ and
$\Cle j^{\mathrm{new}}$ for the value of $\Cle j$ just before and just after
the call. By Lemma~\ref{lem:reruncost}, the call spends
\begin{enumerate}[label=(\roman*)]
\item $O(\Cle j^{\mathrm{old}}+j+1)$ time undoing the old reruns of bands
$\le j$, running its loop over these bands, and doing its bookkeeping;
\item $O(i+1)$ time for each newcomer of a band $i\le j$, to put it onto the
lists $A_0,\dots,A_{i-1}$ when it becomes synced;
\item $O(\Cle j^{\mathrm{new}})$ time building the new reruns of bands $\le j$.
\end{enumerate}
We bound the three totals in turn.

\emph{Undoing and bookkeeping (i).}
Because $s_j\ge\max(1,c\,\Cle j^{\mathrm{old}}/2^j)$, $j+1\le2\cdot2^j$, and
$c\le1$, we have
\[
\Cle j^{\mathrm{old}}+j+1\ \le\ \frac{s_j2^j}{c}+2\cdot2^j\ \le\ \frac{3}{c}\,s_j2^j.
\]
We charge this to the $s_j$ pending events of band $j$, each of which pays
$3/c$ times its weight $2^j$. The sync step zeroes $s_j$,
so each event is charged by at most one replay, and the total over all replays
is $O(K/c)$ by Lemma~\ref{lem:weight}.

\emph{Newcomers (ii).}
A copy becomes synced at most once, and the cost $O(i+1)\leq O(2^i)$ is
proportional to the weight of its entry event in band $i$. The total is $O(K)$
by Lemma~\ref{lem:weight}.

\emph{Building (iii).}
Consider any one rerun of band $i$, built during some replay, and let $C_i$ be
the cost it records; building it took $O(C_i)$ time beyond the $O(1)$ already
counted in~(i). If this rerun is ever undone, it is undone exactly once,
by the next call \proc{Replay}$(j')$ with $j'\ge i$, and at that moment its
$C_i$ is one of the terms of $\Cle{j'}^{\mathrm{old}}$. So the building costs of
all reruns undone by one call \proc{Replay}$(j')$ sum to
$O(\Cle{j'}^{\mathrm{old}})$, which at most doubles the charge of that call
in~(i). The remaining reruns survive to the end, at most one per band, and
took $O(\sum_i C_i)$ time to build, where the $C_i$ are the final values.
No later replay pays for these, so we charge
$\sum_iC_i=\sum_i2^i\pi_i+\sum_i2^i\zeta_i$ to entry events instead: every copy
was created by an \proc{Enter} event, whose weight is $2^h$ if the copy is in
band $h$, and we match each unit of $\pi_i$ and of $\zeta_i$ to a distinct
entry event of weight at least $2^i$.
\begin{itemize}
\item Each unit of $\pi_i$ is an active arrival of a copy of band $i$. Distinct
arrivals belong to distinct copies, and the entry event of a copy of band $i$
has weight exactly $2^i$. Hence $\sum_i2^i\pi_i$ is at most the total weight
of all entry events.
\item Each unit of $\zeta_i$ is a copy $p$ saturated by an arrival of band
$i$. Then $p$ is the arriving copy or one of its earlier neighbours, so $p$
lies in a band $h\ge i$ and its entry event has weight $2^h\ge2^i$. A copy is
saturated at most once in the stored run, so no entry event is used for two
different bands $i$. Hence $\sum_i2^i\zeta_i$ is also at most the total weight
of all entry events.
\end{itemize}
By Lemma~\ref{lem:weight} that total weight is at most $40K$, so
$\sum_iC_i\le80K$.
\end{proof}

\paragraph{The warm-up algorithm.}
It remains to choose a trigger. By Lemma~\ref{lem:hvsgt}, the visible matching
$\xh$ loses at most a $\lambda$ fraction of its weight as long as at most
$\lambda|x|$ events are pending in total. The simplest trigger shares an
allowance of $\varphi|x|$ pending events equally among the
$B=\lfloor\log_2n\rfloor+1$ bands. This already solves the open question of
Le et al.~\cite{LMSV22} (when paired with the rounding of
Section~\ref{sec:output}), at the price of a $\log n$ factor.

\begin{corollary}[Warm-up: $O(U+(K\log n)/\varphi)$ fractional matching]\label{cor:warmup}
In the setting of Theorem~\ref{thm:frac}, suppose 
the replay rule at the end of $\textproc{Update}$
of Algorithm~\ref{alg:base} is (whenever the update caused at least one event):
\[
\textbf{while }\text{some band }j\text{ has }s_j>\frac{\varphi}{B}\,|x|
\ \textbf{do }\proc{Replay}(\text{the largest such }j).
\]
Then at the end of every update $t$, $\xh$ is a fractional matching of $G_t$
with $|\xh|\ge(1-\varphi)\,r_\delta\,\mu_t$, and the algorithm runs in total
time $O(U+(K\log n)/\varphi+\log n)$.
\end{corollary}

\begin{proof}
Each replay zeroes $s_j\ge1$, so $\sum_i s_i$ strictly drops and the loop
terminates. At the end of update $t$ (including updates with no events, which
change neither $s_i$ nor $|x|$), every band satisfies
$s_i\le\frac{\varphi}{B}|x|$, so $\sum_i s_i\le\varphi|x|$ and
Lemma~\ref{lem:hvsgt} with $\lambda=\varphi$ and $\alpha=r_\delta$ from Theorem~\ref{thm:lazy}(b) gives
$|\xh|\ge(1-\varphi)\,r_\delta\,\mu_t$.

For the running time, consider first the replays.
By~\eqref{eq:costsize}, $\Cle j^{\mathrm{old}}\le21\cdot2^j|x|$, so
whenever \proc{Replay}$(j)$ is called we have
$s_j>\frac{\varphi}{B}|x|\ge\frac{\varphi}{21B}\,\Cle j^{\mathrm{old}}/2^j$ and
$s_j\ge1$. Applying Lemma~\ref{lem:payreplays} with $c=\frac{\varphi}{21B}$
gives $O((K\log n)/\varphi)$ time for all replays.

We must also account for running the \textbf{\textit{while}} loop itself. Testing its condition means looking at all $B$ bands,
which we call a \emph{scan} and which takes $O(B)$ time. Every scan ends in one
of two ways. Either no band qualifies and the loop exits; this happens once
per update that runs the loop, and each such update caused at least one event.
Or some band $j$ qualifies and \proc{Replay}$(j)$ is called; this zeroes
$s_j\ge1$, so it clears at least one pending event, and an event is cleared
only once. Either way the number of scans of that kind is at most the number
of events, so there are at most $2\cdot40K$ scans by Lemma~\ref{lem:weight},
taking $O(KB)=O(K\log n)$ time in total.

Adding $O(K)$ for handling events, $O(\log n)$ for setting up the per-band
arrays (Section~\ref{sec:twophase}), and $O(U)$ per-update overhead completes
the proof.
\end{proof}

Why does this uniform rule lose a $\log n$ factor? Consider $\mu$ disjoint
stars of degree $8$: the centres sit in band $3$ (window $[4,32)$) and the
leaves sit in band $0$. Every leaf insertion or deletion keeps its centre in
band $3$ and only creates an event in band $0$, which has replay cost
$\Omega(\mu)$ yet allowance only $\varphi\mu/B$, causing $\Omega(\mu)$ work
every $\varphi\mu/B$ leaf updates---$\Omega((\log n)/\varphi)$ work per input
edge.

%% file: 5.RemovingLogn.tex
\section{Removing the \texorpdfstring{$\log n$}{log n} factor}\label{sec:linear}

Observe that the factor $B=O(\log n)$ entered Corollary~\ref{cor:warmup} in only two places:
(1)~bounding $\Cle j\le21\cdot2^j|x|$ while dividing the $\varphi|x|$ budget
equally by $B$, and (2)~scanning all $B$ bands on every update with an event
and after every replay. We remove both by changing \emph{only} the replay
rule at line~\ref{line:trigger} of Algorithm~\ref{alg:base}, and this proves
Theorem~\ref{thm:frac}.

\paragraph{Thresholds matched to costs.}
Lemma~\ref{lem:payreplays} asks only that $s_j\ge c\,\Cle j/2^j$ before
\proc{Replay}$(j)$. The uniform threshold $\frac{\varphi}{B}|x|$ of the warm-up
guarantees this through the crude bound $\Cle j\le21\cdot2^j|x|$
of~\eqref{eq:costsize}, and therefore only with $c=\varphi/(21B)$. We now use
the condition itself as the threshold, with $c$ of order $\varphi$. The total
allowance stays $O(\varphi|x|)$: each active arrival or saturation in band $i$
adds $2^i$ to $\Cle j$ for all $j\ge i$, and dividing by $2^j$ makes these
contributions decay geometrically ($\sum_{j\ge i}2^{i-j}\leq2$), so the thresholds
sum to $O(\varphi|x|)$ across all $B$ bands. Accordingly, we set band $j$'s
replay threshold to
\[
T_j\ :=\ \frac{c_T\,\Cle j}{2^j},\qquad\text{where}\quad c_T:=\frac{\varphi}{42},
\]
and maintain the total pending-event counter $S:=\sum_j s_j$ (initially $0$,
incremented by $1$ on every \proc{Enter} or \proc{Leave}, and decremented by
$s_i$ whenever the sync step of \proc{Replay} zeroes $s_i$).

\begin{lemma}[Geometric threshold sum]\label{lem:thresholds}
At every moment outside \proc{Replay}, $\sum_j T_j\le\varphi\,|x|$.
Consequently, whenever $S>\varphi\,|x|$, some band $j$ has $s_j>T_j$, so a replay is called.
\end{lemma}

\begin{proof}
By~\eqref{eq:costsize},
$\sum_i C_i/2^i=\sum_i(\pi_i+\zeta_i)\le21|x|$. Exchanging sums
with $c_T=\varphi/42$ yields
\[
\sum_j T_j\ =\ c_T\sum_i C_i\sum_{j\ge i}2^{-j}\ \le\
2c_T\sum_i\frac{C_i}{2^i}\ \le\ 42c_T\,|x|\ =\ \varphi\,|x|,
\]
using the fact that $\sum_{j\geq i} 2^{-j} = 2^{-i}\sum_{j\geq i}2^{i-j} \leq 2^{-i}\sum_{k\geq0}2^{-k}\leq 2^{-i} \cdot 2$.
When $S>\varphi|x|$, we have $\sum_j s_j=S>\varphi|x|\ge\sum_j T_j$, so
some band has $s_j>T_j$.
\end{proof}

\paragraph{The replay rule.}
The algorithm tolerates $\varphi|x|$ pending events in total. Whenever more
are pending, Lemma~\ref{lem:thresholds} promises a band that has reached its
threshold, and we replay the \emph{lowest} such band
(Algorithm~\ref{alg:sweep}). To find it we examine the bands in the order
$j=0,1,2,\dots$, updating the prefix sum $\Cle j=\Cle{j-1}+C_j$ in $O(1)$ time
per band, and stop at the first $j$ with $s_j>T_j$.

\begin{algorithm}[ht]
\caption{Linear-time replay rule (replaces line~\ref{line:trigger} of Algorithm~\ref{alg:base}).}
\label{alg:sweep}
\small
\begin{algorithmic}[1]
\While{$S>\varphi\,|x|$} \label{line:sweep}
  \State $j\gets$ the smallest band index with $s_j>T_j$
     \Comment{examine $j=0,1,2,\dots$ in turn} \label{line:findj}
  \State \Call{Replay}{$j$}
\EndWhile
\Statex \textit{With this rule, \proc{Enter}/\proc{Leave} increment $S\gets S+1$ and the sync step of \proc{Replay} subtracts each zeroed $s_i$ from $S$.}
\end{algorithmic}
\end{algorithm}

Why the lowest band and not the highest? The search stops at band $j$ after
$O(j+1)$ steps, however many of the bands below $j$ are empty, and
Lemma~\ref{lem:payreplays} already allows $O(j+1)$ additional bookkeeping in
each call \proc{Replay}$(j)$. In other words, the search is paid for by the
replay it leads to: band $j$ has a pending event, of weight $2^j\ge j+1$, and
the replay clears it. Searching for the highest qualifying band would instead
mean looking at bands above it, for which nothing pays. In particular no data
structure is needed to skip empty bands.

\begin{proof}[Proof of Theorem~\ref{thm:frac}]
Run Algorithm~\ref{alg:base} with line~\ref{line:trigger} replaced by
Algorithm~\ref{alg:sweep}.

\emph{The loop terminates.} Each iteration finds a band $j$ by
Lemma~\ref{lem:thresholds}. Since $s_j>T_j\ge0$ and $s_j$ is an integer,
$s_j\ge1$, so \proc{Replay}$(j)$ clears at least one pending event, and a
replay creates none. Hence $S$ strictly decreases in every iteration. A replay
may change $|x|$, and with it every threshold; this does no harm, because the
loop condition is tested again with the new $|x|$ and
Lemma~\ref{lem:thresholds} holds at every moment outside \proc{Replay}.

\emph{The guarantee.} At the end of every update $t$ the loop has stopped
with $\sum_i s_i=S\le\varphi|x|$. Lemma~\ref{lem:hvsgt} (with
$\lambda=\varphi$ and $\alpha=r_\delta$ by Theorem~\ref{thm:lazy}(b)) gives that $\xh$ is a fractional matching of $G_t$ with
$|\xh|\ge(1-\varphi)\,r_\delta\,\mu_t$.

\emph{The running time.} 
All events, now also incrementing $S$, take $O(K)$ time in total, as shown at
the start of Section~\ref{sec:warmup} (each event costs time proportional to its
weight, and the total weight is at most $40K$ by Lemma~\ref{lem:weight}).
Every call
\proc{Replay}$(j)$ is made with $s_j\ge1$ and $s_j>c_T\Cle j/2^j$, so
Lemma~\ref{lem:payreplays} applies with $c=c_T=\varphi/42$, the $O(j+1)$
search that precedes the call counting as its bookkeeping; all replays and
all searches together take $O(K/\varphi)$ time. Each test of the loop
condition takes $O(1)$ time, and there is at most one test per replay and one
per update. Adding $O(\log n)$ setup of the per-band arrays and $O(U)$
per-update overhead completes the proof.
\end{proof}

%% file: 6.Rounding.tex
\section{Turning the fractional matching into a matching}\label{sec:output}

By the properties of $\textproc{LazyArrive}$, at the end of each update $t$, the support $R_t:=\{e:\xh_e>0\}$ is already a
\textit{sparse} bipartite subgraph of $G_t$ whose maximum matching is at least $|\xh|$.
$R_t$ changes far more often than the graph does: a vertex that
changes band loses all its $\xh$-edges, and a replay can move weight to
different edges. This does not hurt an output matching $M$, because an edge
of $M$ that leaves $R_t$ is still an edge of $G_t$ unless one of its endpoints
is deleted.
We can therefore
maintain a large matching of $G_t$ lazily. Fix an accuracy parameter
$\eps\in(0,\frac13]$. We rebuild the matching by running $O(1/\eps)$ phases of
Hopcroft--Karp on $R_t$, and we do so only when the number of non-isolated
vertex updates since the last rebuild exceeds an $\eps$ fraction of the size of
the matching found at that rebuild.

\begin{lemma}[Sparse support]\label{lem:support}
Let $\Delta:=2/\delta$. At the end of every update $t$:
(a)~$R_t$ is a bipartite subgraph of $G_t$ of maximum degree at most $\Delta$;
and (b)~$\mu(R_t)\ge|\xh|$.
\end{lemma}

\begin{proof}
Lemma~\ref{lem:hvsgt}(b) gives $R_t\subseteq G_t$ (hence $R_t$ is bipartite)
and, via K\H{o}nig's theorem~\cite{Kon31} on $R_t$, $\mu(R_t)\ge|\xh|$. Degree
$\le\Delta$ follows from Lemma~\ref{lem:onerun}, Theorem~\ref{thm:lazy}(c), and
$\xh\le x$.
\end{proof}

The algorithm keeps $R_t$ explicitly, as adjacency lists together with a list
of its positive-degree vertices. With doubly linked lists this takes $O(1)$
time per write to $\xh$, so it is absorbed into the running time of
Theorem~\ref{thm:frac}.

We need one textbook property of Hopcroft and Karp's algorithm~\cite{HK73}:
each phase runs in linear time, and after $k$ phases from $\emptyset$ every
augmenting path has length at least $2k+1$.

\begin{lemma}[Bounded-phase Hopcroft--Karp]\label{lem:hk}
On a bipartite graph $R$ with $e(R)$ edges and given positive-degree vertices,
$k:=\lceil1/\eps\rceil$ phases of Hopcroft--Karp run in $O(k\,e(R)+1)$ time and
return a matching $M$ with $|M|\ge(1-\eps)\,\mu(R)$.
\end{lemma}

\begin{proof}
For a maximum matching $M^*$, $M\triangle M^*$ contains at least $\mu(R)-|M|$
vertex-disjoint $M$-augmenting paths, each containing at least $k$ edges of $M$.
Thus $|M|\ge k(\mu(R)-|M|)$, or $|M|\ge\frac{k}{k+1}\mu(R)\ge(1-\eps)\mu(R)$.
\end{proof}

\paragraph{Lazy rebuild rule.}
Recall that $\eps\in(0,\frac13]$ is fixed and $k=\lceil1/\eps\rceil$. Besides
$R_t$, maintain a current matching $M\subseteq G_t$, the size $m_0$
of $M$ at the last rebuild (initially $0$), and a counter $u$ of non-isolated
vertex updates (those inserting or deleting a vertex with at least one edge)
since the last rebuild (initially $0$).
\begin{itemize}
\item \emph{On update $t$:} if a vertex $v$ is deleted and matched in $M$,
remove its matched edge from $M$ and report it. If update $t$ inserted or
deleted at least one edge, increment $u\gets u+1$.
\item \emph{At the end of update $t$:} if $u>\eps m_0$, \emph{rebuild}:
2-colour $R_t$ by breadth-first search, run $k$ phases of Hopcroft--Karp on
$R_t$ from $\emptyset$ to obtain $M$, set $m_0\gets|M|$ and $u\gets0$, and
report the symmetric difference with the previous $M$ (after any removals above applied). Output $M_t:=M$.
\end{itemize}

Why is a rebuild cheap per counted update? When $u>\eps m_0$ triggers a rebuild,
$\mu_t$ is $O(u/\eps)$; K\H{o}nig's theorem then turns bounded degree $\Delta=2/\delta$
into an $O(\frac{u}{\eps\delta})$ bound on the \emph{total number of edges} of $R_t$,
so the $u$ non-isolated updates pay for the entire Hopcroft--Karp run.

\begin{lemma}[Output matching]\label{lem:output}
Suppose $|\xh|\ge\alpha_0\,\mu_t$ (with $\alpha_0 \in (0,1]$) holds at the end of every update $t$, and
let $a:=(1-\eps)\alpha_0>0$.
\begin{enumerate}[label=(\alph*)]
\item At the end of every update $t$, $M_t$ is a matching of $G_t$ with
$|M_t|\ge(1-\eps)\,a\,\mu_t=(1-\eps)^2\alpha_0\,\mu_t$.
\item Across the entire run, the output rule spends $O(K/(a\delta\eps^2)+U)$
total time and makes $O(K/(a\eps))$ matching changes.
\end{enumerate}
\end{lemma}

\begin{proof}
(a) The logic is similar to the newcomer/ghost analysis in Lemma \ref{lem:hvsgt}. Always $M_t\subseteq G_t$. At any rebuild (at time $t_0$),
Lemmas~\ref{lem:hk} and~\ref{lem:support}(b) give
$m_0=|M_{t_0}|\ge(1-\eps)\mu(R_{t_0})\ge(1-\eps)|\xh|\ge a\,\mu(G_{t_0})$.
Now consider any update $t$. If update $t$ rebuilds, then $|M_t|\ge a\,\mu_t$,
which is stronger than claimed. Otherwise let $t_0<t$ be
the last rebuild (or $t_0=0$ with $M_0=\emptyset,m_0=0$). Isolated updates
change neither $M$ nor $\mu$. Of the non-isolated updates since $t_0$, let $D$
be the number of deletions and $I$ the number of insertions, so that
$D+I=u\le\eps m_0$. The two kinds of update do different damage: only a
deletion can remove an edge of $M$, and it removes at most one; only an
insertion can increase $\mu$, and it increases it by at most $1$. Hence
\[
|M_t|\ \ge\ m_0-D
\qquad\text{and}\qquad
\mu_t\ \le\ \mu(G_{t_0})+I\ \le\ \frac{m_0}{a}+I .
\]
Using $D\le\eps m_0-I$ in the first bound, and then $a(1-\eps)\le1$,
\[
|M_t|\ \ge\ (1-\eps)\,m_0+I\ \ge\ (1-\eps)\,m_0+a(1-\eps)\,I
\ =\ a(1-\eps)\Bigl(\frac{m_0}{a}+I\Bigr)\ \ge\ a(1-\eps)\,\mu_t .
\]

\noindent(b) Suppose update $t$ rebuilds. Since $u>\eps m_0\ge0$ is an integer,
$u\ge1$ and $m_0<u/\eps$, so
\[
\mu(R_t)\ \le\ \mu_t\ \le\ \mu(G_{t_0})+u\ \le\ \frac{m_0}{a}+u\ <\
\left(\frac{1}{a\eps}+1\right)u\ =\ O\!\left(\frac{u}{a\eps}\right).
\]
By K\H{o}nig's theorem~\cite{Kon31}, $R_t$ has a vertex cover of size
$\mu(R_t)$, and each vertex meets at most $\Delta=2/\delta$ edges of $R_t$, so
$e(R_t)\le\Delta\mu(R_t)=O(\Delta u/(a\eps))$. Running BFS, $k$ phases of
Hopcroft--Karp, and reporting at most $m_0+\mu(R_t)=O(u/(a\eps))$ changed
matching edges takes $O(k\Delta u/(a\eps))=O(u/(a\delta\eps^2))$ time and
$O(u/(a\eps))$ matching changes, paid by the $u$ non-isolated updates before
$u$ is reset to $0$. Because each non-isolated update inserts or deletes at
least one edge, there are at most $2K$ counted updates in total, giving
$O(K/(a\delta\eps^2))$ rebuild time, $O(K/(a\eps))$ matching changes, and
$O(U)$ per-update overhead.
\end{proof}

\begin{proof}[Proof of Theorem~\ref{thm:main}]
Run Algorithm~\ref{alg:base} with the replay rule of
Algorithm~\ref{alg:sweep} and the fixed-grid rule \proc{LazyArrive} of
Theorem~\ref{thm:lazy}, together with the lazy rebuild output rule. The three
results compose as follows. Theorem~\ref{thm:lazy}(b) gives
$r_\delta=1/(\beta+77\delta)$. Theorem~\ref{thm:frac} then gives
$|\xh|\ge\alpha_0\,\mu_t$ with $\alpha_0=(1-\varphi)\,r_\delta$; and
Lemma~\ref{lem:output}(a) gives $|M_t|\ge(1-\eps)^2\alpha_0\,\mu_t$.
Altogether,
\[
|M_t|\ \ge\ \frac{(1-\eps)^2(1-\varphi)}{\beta+77\delta}\ \mu_t ,
\]
as promised in~\eqref{eq:ratio}. The parameters may be any rational
$\eps\in(0,\frac13]$, any rational $\varphi\in(0,10^{-3}]$, and any power of
two $\delta\in(0,2^{-10}]$. As all three tend to $0$ the right-hand side tends
to $\mu_t/\beta$, so for every fixed $\rho<1/\beta$ we can fix parameters,
depending only on $\rho$, for which it is at least $\rho\,\mu_t$.

For the running time, the parameters are constants once $\rho$ is fixed.
Because $\varphi,c_T,\eps$ are fixed rationals and $|x|\in\delta^2\mathbb{Z}$
fits in $O(1)$ machine words, all threshold comparisons in
Algorithm~\ref{alg:sweep} and the output rule take $O(1)$ exact integer word
operations. Theorem~\ref{thm:frac} and Lemma~\ref{lem:output}(b) then give
total time $O_\rho(K+U+\log n)$.

Finally, for $\rho=0.5255$ we may take
\[
\varphi=2.4\cdot10^{-4},\qquad\delta=2^{-17},\qquad\eps=10^{-5},
\]
for which $r_\delta\ge0.525942$, then $\alpha_0=(1-\varphi)\,r_\delta\ge0.525816$,
and finally $|M_t|\ge(1-\eps)^2\alpha_0\,\mu_t\ge0.5258\,\mu_t\ge0.5255\,\mu_t$.
\end{proof}

%% file: 7.Remarks.tex
\section{Remarks}\label{sec:remarks}

\paragraph{Tightness and future work.}
The limiting ratio $1/\beta=0.5261\ldots$ of Theorem~\ref{thm:main} is the one
that Tang~\cite{Tan26} recently proved optimal for fractional two-sided online
bipartite matching; whether degree-ordered arrivals permit a
better online ratio is open, as is whether $\mu(R_t)$ strictly exceeds $r\mu_t$.
Bipartiteness of $G_t$ entered only in Section~\ref{sec:output}, via two tools:
K\H{o}nig's theorem (to bound $\mu(R_t)\ge|\xh|$ and $e(R_t)\le\Delta\mu(R_t)$)
and Hopcroft--Karp (to round $R_t$). There is also a preliminary follow-up result that achieves the same ratio
in \emph{general} graphs in $O(K+U+\log n)$ total time by proving that the
fractional matching produced by \proc{LazyArrive} lies inside the general-graph matching polytope. The author intends to update this manuscript as soon as that result is also thoroughly verified.

\paragraph{The constant.}
The constant hidden in $O_\rho(K+U+\log n)$ is impractically large. It comes from
three sources: the replays, whose cost per unit of event weight grows like
$1/(\delta\varphi)$; the output, since each rebuild reads the whole support, of
degree up to $2/\delta$, in $k=\lceil1/\eps\rceil$ phases; and the margins
$\varphi,\delta,\eps$ needed to stay above $0.5255$. Relaxing the parameters
trades ratio for speed (for example, $\delta=2^{-12}$ and $\eps=10^{-3}$ with
$\varphi=10^{-3}$ give $|M_t|\ge0.519\,\mu_t$ by~\eqref{eq:ratio}), but even
then the algorithm
remains far above the cost of simple heuristics.

\section*{AI Disclosure and Methodology} The core idea of applying Wang and Wong's water-filling algorithm was discovered by Claude Opus 5.5. Interestingly, the algorithm dropped out while researching lower bounds on vertex-update dynamic matching, where the author conjectured that a better-than-1/2-approximate vertex-update dynamic matching is conditionally hard. The initial algorithm had an $O((U+K) \log^6 n)$ runtime, and subsequent simplifications by the author and AI agents cut the polylog factor to a one-time $O(\log n)$ preprocessing time. There was also a valid suggestion for removing the additive $O(\log n)$ term once and for all, but the author decided to reject it for overall conciseness.
AI also proposed the Hopcroft--Karp step, which the author refined for a simpler exposition. Gemini Neon, GPT-6.2 Astra, and Claude Fable 5.2 also helped refine the exposition's readability and structure.
The author takes complete responsibility for the correctness of this work.

\section*{Acknowledgments} The author thanks Professor Satish Rao for many helpful discussions and feedback.

%% file: appendix_A.tex
\section{The fixed-grid online rule}\label{app:ww}

This appendix constructs \proc{LazyArrive} and proves Theorem~\ref{thm:lazy}.
The rule is the water-filling rule of Wang and Wong~\cite{WW15} with a single
change: every weight moves in steps of a fixed size $\delta$. We first recall
what water-filling is and why it needs a budget
(Section~\ref{app:greedy}), then derive Wang and Wong's rule and its budget
function $f$ (Section~\ref{app:wwrule}), then state the rule on a grid
(Section~\ref{app:grid}), and finally prove Theorem~\ref{thm:lazy}
(Section~\ref{app:proof}).

The analysis has one idea. Wang and Wong's proof rests on the fact that every
arrival spends \emph{exactly} its budget; i.e. it fills water levels up to its maximum allowance. On a grid this is no longer possible,
but the grid rule never spends more than its budget and falls short of it by
only $O(\delta)$. Not overspending keeps $x$ a fractional matching, with no
loss; the small shortfall costs $O(\delta)$ in the ratio.

Throughout, the vertices of a graph $H$ arrive one at a time, $N(q)$ is the set
of earlier neighbours of an arriving vertex $q$, and as in
Section~\ref{sec:bb} we write $x(v)=\sum_{e\ni v}x_e$ for the load of a vertex
and $|x|=\sum_e x_e$.

\subsection{Water-filling, and why greedy is not enough}\label{app:greedy}

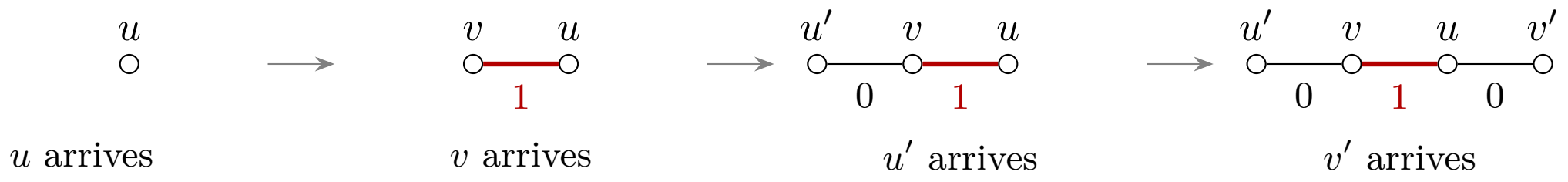
\begin{figure}[ht]
\centering
\begin{tikzpicture}[scale=0.82, font=\small, >=Stealth,
  vx/.style={circle, draw, fill=white, inner sep=1.6pt}]
  \foreach \k/\t in {0/{$u$ arrives}, 1/{$v$ arrives}, 2/{$u'$ arrives}, 3/{$v'$ arrives}} {
    \begin{scope}[xshift=\k*4.6cm]
      \node[font=\footnotesize] at (1.5,-0.95) {\t};
    \end{scope}
  }
  \begin{scope}[xshift=0cm]
    \node[vx] (c) at (2,0) {}; \node[above=2pt] at (c) {$u$};
  \end{scope}
  \begin{scope}[xshift=4.6cm]
    \node[vx] (b) at (1,0) {};
    \node[vx] (c) at (2,0) {}; \draw[very thick, red!70!black] (b) -- node[below=1pt, font=\footnotesize] {$1$} (c);
    \node[above=2pt] at (b) {$v$}; \node[above=2pt] at (c) {$u$};
  \end{scope}
  \begin{scope}[xshift=9.2cm]
    \node[vx] (a) at (0,0) {}; \node[vx] (b) at (1,0) {};
    \node[vx] (c) at (2,0) {}; \draw (a) -- node[below=1pt, font=\footnotesize] {$0$} (b);
    \draw[very thick, red!70!black] (b) -- node[below=1pt, font=\footnotesize] {$1$} (c);
    \node[above=2pt] at (a) {$u'$}; \node[above=2pt] at (b) {$v$}; \node[above=2pt] at (c) {$u$};
  \end{scope}
  \begin{scope}[xshift=13.8cm]
    \node[vx] (a) at (0,0) {}; \node[vx] (b) at (1,0) {};
    \node[vx] (c) at (2,0) {}; \node[vx] (d) at (3,0) {};
    \draw (a) -- node[below=1pt, font=\footnotesize] {$0$} (b);
    \draw[very thick, red!70!black] (b) -- node[below=1pt, font=\footnotesize] {$1$} (c);
    \draw (c) -- node[below=1pt, font=\footnotesize] {$0$} (d);
    \node[above=2pt] at (a) {$u'$}; \node[above=2pt] at (b) {$v$};
    \node[above=2pt] at (c) {$u$}; \node[above=2pt] at (d) {$v'$};
  \end{scope}
  \foreach \k in {0,1,2} { \draw[->, gray] (\k*4.6+3.45,0) -- (\k*4.6+4.15,0); }
\end{tikzpicture}
\caption{Greedy water-filling on the path $u'\,v\,u\,v'$ with arrival order
$u,v,u',v'$. The vertex $v$ fills the edge $uv$ completely, so greedy ends with
$|x|=1$ although $\mu=2$.}
\label{fig:greedy}
\end{figure}

When $q$ arrives, an online rule must fix the weights $x_{pq}$ of the edges to
the earlier neighbours $p\in N(q)$, immediately and irrevocably. \emph{Water-filling}
does this by pouring weight onto the least loaded neighbours first, so that
their levels rise together like water in connected vessels. The natural greedy
version pours until $q$ or all its neighbours are full. It is only
$\frac12$-competitive: on the path of Figure~\ref{fig:greedy}, the vertex $v$
puts weight~$1$ on the first edge it sees, and the two edges that arrive later
find both of their useful endpoints full.

The mistake is to commit everything to the first edge. A good rule holds part
of each vertex in reserve for neighbours that may arrive later, and the whole
question is how much.

\subsection{Wang and Wong's rule}\label{app:wwrule}

We now derive Wang and Wong's rule, in the notation of this paper. The
derivation is heuristic up to Lemma~\ref{lem:f}; its purpose is to explain
where the functions $f$ and $F$ and the constant $\beta$ come from. Nothing in
it is used in the proof of Theorem~\ref{thm:lazy} except the definitions and
Lemma~\ref{lem:f}.

\paragraph{Dual weights and the goal.}
Next to the edge weights $x$, the rule keeps a weight $y_v\in[0,1]$ at every
vertex, initially $0$ and never decreased, which measures how much of $v$ has
been used up. When $q$ arrives, the rule chooses a \emph{water level}
$\theta\in[0,1]$, raises every earlier neighbour $p$ with $y_p<\theta$ up to
$y_p=\theta$, and sets $y_q=1-\theta$. We write
\[
\sigma\ :=\ \sum_{p\in N(q)}\max(\theta-y_p,\,0) = \sum_{p\in N(q) : y_p < \theta} (\theta-y_p)
\]
for the \emph{total raise} of the arrival. Immediately after the arrival,
every $p\in N(q)$ has $y_p\ge\theta$ and $y_q=1-\theta$, so $y_p+y_q\ge1$; as
$y$ never decreases, this stays true. Hence $y$ is a valid vertex cover of $H$, and
summing over a maximum matching gives $\sum_v y_v\ge\mu(H)$. Our goal then becomes
designing a way to maintain edge weights $x$ such that
\begin{equation}\label{eq:goal}
 \beta\,|x| \ \geq\ \sum_v y_v\ 
\end{equation}
for a constant $\beta < 2$: then $|x|\ge\mu(H)/\beta$, which beats $\mu(H)/2$. The aim is to make $\beta$
as small as possible while keeping $x$ a \textit{fractional matching}.

\paragraph{The dual accounting determines $F$.}
The bound~\eqref{eq:goal} holds if every arrival increases $\beta|x|$ by at
least as much as $\sum_vy_v$. The increase in $\beta|x|$ is just $\beta$ times the sum of edge weights assigned to the new edges, $\beta\sum_{p\in N(q)}x_{pq}$.
An arrival increases $\sum_vy_v$ by
$\sigma+(1-\theta)$: the raises, and $y_q$. Let it pay each raised neighbour
in proportion to its raise,
\[
x_{pq}\ :=\ \max(\theta-y_p,\, 0)\,\frac{F(\theta)}{\beta},
\]
for a function $F$ still to be chosen (it will turn out to be decreasing), so that $\beta|x|$ increases by
$\sigma F(\theta)$. Then, increases need to satisfy
\begin{equation}\label{eq:need}
\sigma\,F(\theta)\ \ge\ \sigma+(1-\theta).
\end{equation}
How large should $\sigma$ be? Wang and Wong prescribe a \emph{budget}, a
\textbf{decreasing function} $f\colon[0,1]\to(0,1)$, and the rule that the water rises
as far as the budget allows, that is, to the largest level $\theta$ whose
total raise $\sigma$ is at most $f(\theta)$. The total raise grows continuously with
$\theta$ from $0$, while $f$ decreases and stays positive. So the rule stops in
one of two ways: either the two values meet and \textit{budget is spent exactly}, $\sigma=f(\theta)$, or \textit{the water reaches level~$1$ first}, with budget to spare, and $\theta=1$. In the first case~\eqref{eq:need} holds, with
equality, precisely when
\begin{equation}\label{eq:F}
F(\theta)\ :=\ 1+\frac{1-\theta}{f(\theta)} ,
\end{equation}
and in the second case~\eqref{eq:need} reads $\sigma F(1)\ge\sigma$, which also
holds with equality since $F(1)=1$. With this choice of $F$ the
goal $\beta\,|x| \ \geq\ \sum_v y_v$ is met, for \textit{any} budget~$f$.

\paragraph{Feasibility determines $f$ and $\beta$.}
It remains to keep every load $x(v)\leq1$ to keep $x$ as a fractional matching. Consider a vertex $u$ that arrives
at level $\theta$, so that $y_u$ starts at $w:=1-\theta$. Its own arrival gives
it load $\sigma F(\theta)/\beta\le f(\theta)F(\theta)/\beta=(f(1-w)+w)/\beta$.
Later, an arrival at some level $\theta'$ may raise $y_u$ from $y$ to
$y'\le\theta'$, which adds $(y'-y)F(\theta')/\beta$ to the load of $u$. \textit{If $F$
is decreasing}, which we prove in (F2) below, this is at most $\frac1\beta\int_y^{y'}F(s)\,ds$. Since $y_u$
only ever moves upwards through $[w,1]$, the load of $u$ never exceeds
\[
\frac1\beta\Bigl(f(1-w)+w+\int_w^1F(s)\,ds\Bigr).
\]
So $x$ is a fractional matching as soon as the bracket is at most $\beta$ for
every $w\in[0,1]$. A budget that wastes nothing makes the bracket \emph{equal}
to $\beta$ for every $w$; Wang and Wong achieve this, and it is identity~(F3) below. 
Setting $w=1$ in it gives $\beta=1+f(0)$.
Wang and Wong~\cite{WW15} use the following
solution. Let $\kappa=1.19967\ldots$ be the root in $(1,\infty)$ of
$\coth\kappa=\kappa$, set $\kappa_\pm:=(\kappa\pm1)/2$, so that
$\kappa_+-\kappa_-=1$ and $\kappa_++\kappa_-=\kappa$, and define
\[
f(w)\ :=\ (\kappa_+-w)^{\kappa_+/\kappa}\,(w+\kappa_-)^{\kappa_-/\kappa}\quad
(w\in[0,1]),\qquad \beta\ :=\ 1+f(0),
\]
with $F$ given by~\eqref{eq:F}. Numerically, $f(0)=0.9007617\ldots$,
$f(1)=0.1219048\ldots$, $\beta=1.9007617\ldots<2$ and
$1/\beta=0.5261048\ldots>1/2$. The lemma below holds for every $\kappa>1$; the
particular value of $\kappa$ is the one that minimises $\beta$.

From here on the argument is rigorous, and we use only the following
properties of $f$ and $F$.

\begin{lemma}[Properties of $f$ and $F$]\label{lem:f}
The function $f$ is positive and decreasing on $[0,1]$, and for $w\in[0,1]$:
\begin{enumerate}[label=\textup{(F\arabic*)}, leftmargin=3.2em]
\item $f'(w)\,f(1-w)=-w$;
\item $F$ is decreasing, with $F(1)=1$;
\item $\displaystyle f(1-w)+w+\int_w^1F(s)\,ds=\beta$.
\end{enumerate}
Moreover $|f'|\le L_f:=1/f(0)$ and $|F'|\le L_F:=1/f(1)$ on $[0,1]$.
\end{lemma}

\begin{proof}
Put $P(w):=(\kappa_+-w)(w+\kappa_-)=\kappa_+\kappa_-+w(1-w)$. Both factors are
positive on $[0,1]$ because $\kappa_+-1=\kappa_->0$, so $f>0$. Replacing $w$ by
$1-w$ exchanges the two factors, and the exponents of $f$ add up to $1$; hence
$f(w)f(1-w)=P(w)$. Differentiating $\log f$,
\[
\frac{f'(w)}{f(w)}\ =\ -\frac{\kappa_+/\kappa}{\kappa_+-w}+\frac{\kappa_-/\kappa}{w+\kappa_-}
\ =\ \frac{-\kappa_+(w+\kappa_-)+\kappa_-(\kappa_+-w)}{\kappa\,P(w)}\ =\ -\frac{w}{P(w)},
\]
which is~(F1) after multiplying by $f(w)f(1-w)=P(w)$. In particular $f$ is
decreasing, and $|f'(w)|=w/f(1-w)$.%

By~(F1) at $1-w$ we have $|f'(1-w)|=(1-w)/f(w)$, that is,
$F(w)=1+|f'(1-w)|$. So the derivative of the left-hand side of~(F3) is
$-f'(1-w)+1-F(w)=0$, and its value at $w=1$ is $f(0)+1=\beta$. This
proves~(F3).

For~(F2), clearly $F(1)=1$, and
\[
\frac{d}{dw}\,\frac{w}{f(1-w)}\ =\
\frac{f(1-w)-w\,|f'(1-w)|}{f(1-w)^2}\ =\
\frac{P(w)-w(1-w)}{f(w)\,f(1-w)^2}\ =\ \frac{\kappa_+\kappa_-}{f(w)\,f(1-w)^2}\ >\ 0 .
\]
Thus $|f'(w)|=w/f(1-w)$ is increasing, so $F(w)=1+|f'(1-w)|$ is decreasing and
$|f'|\le|f'(1)|=1/f(0)$. Finally, replacing $w$ by $1-w$ in the last display
and using $P\ge\kappa_+\kappa_-$,
\[
|F'(w)|\ =\ \frac{\kappa_+\kappa_-}{f(1-w)\,f(w)^2}\ =\ \frac{\kappa_+\kappa_-}{P(w)\,f(w)}
\ \le\ \frac1{f(w)}\ \le\ \frac1{f(1)} .\qedhere
\]
\end{proof}

\subsection{The rule on a grid}\label{app:grid}

The continuous rule above can create edges of arbitrarily small weight, and it
computes with real numbers. Theorem~\ref{thm:lazy} asks for the opposite: few
positive edges at each vertex (part~(c), which makes the rounding of
Section~\ref{sec:output} cheap) and exact arithmetic on the word RAM. Both
follow from one restriction. Fix a power of two $\delta\in(0,2^{-10}]$ and
allow dual weights only on the grid
$G_\delta:=\delta\mathbb{Z}\cap[0,1]$.

\begin{figure}[ht]
\centering
\begin{tikzpicture}[scale=0.98, font=\small, >=Stealth]
  \foreach \y in {0, 0.45, 0.90, 1.35, 1.80, 2.25, 2.70} {
    \draw[gray!25] (0, \y) -- (6.8, \y);
  }
  \draw[->] (0,0) -- (7.0,0) node[right, font=\footnotesize] {earlier neighbours $N(q)$};
  \draw[->] (0,0) -- (0,3.05) node[above, font=\footnotesize] {dual weight $y_p$};
  \node[left, font=\footnotesize] at (0,0) {$0$};
  \node[left, font=\footnotesize] at (0,2.70) {$1$};
  \draw (-0.07, 2.70) -- (0.07, 2.70);

  \fill[blue!18] (0.5, 0) rectangle (1.2, 0.45);
  \draw[blue!60!black, thick] (0.5, 0) rectangle (1.2, 0.45);
  \foreach \y in {0.45, 0.90, 1.35} {
    \fill[green!22] (0.5, \y) rectangle (1.2, \y+0.45);
    \draw[green!50!black, thick] (0.5, \y) rectangle (1.2, \y+0.45);
  }
  \node[below, font=\scriptsize] at (0.85, 0) {$p_1$};

  \fill[blue!18] (1.6, 0) rectangle (2.3, 0.90);
  \draw[blue!60!black, thick] (1.6, 0) rectangle (2.3, 0.90);
  \foreach \y in {0.90, 1.35} {
    \fill[green!22] (1.6, \y) rectangle (2.3, \y+0.45);
    \draw[green!50!black, thick] (1.6, \y) rectangle (2.3, \y+0.45);
  }
  \node[below, font=\scriptsize] at (1.95, 0) {$p_2$};

  \fill[blue!18] (2.7, 0) rectangle (3.4, 0.90);
  \draw[blue!60!black, thick] (2.7, 0) rectangle (3.4, 0.90);
  \fill[green!22] (2.7, 0.90) rectangle (3.4, 1.35);
  \draw[green!50!black, thick] (2.7, 0.90) rectangle (3.4, 1.35);
  \draw[red!70!black, dashed, thick] (2.7, 1.35) rectangle (3.4, 1.80);
  \node[red!70!black, font=\scriptsize\bfseries] at (3.05, 1.575) {$\times$};
  \node[below, font=\scriptsize] at (3.05, 0) {$p_3$};

  \fill[blue!18] (3.8, 0) rectangle (4.5, 1.35);
  \draw[blue!60!black, thick] (3.8, 0) rectangle (4.5, 1.35);
  \node[below, font=\scriptsize] at (4.15, 0) {$p_4$};

  \fill[blue!18] (4.9, 0) rectangle (5.6, 2.25);
  \draw[blue!60!black, thick] (4.9, 0) rectangle (5.6, 2.25);
  \node[below, font=\scriptsize] at (5.25, 0) {$p_5$};

  \fill[gray!22] (6.0, 0) rectangle (6.7, 2.70);
  \draw[gray!65, dashed, thick] (6.0, 0) rectangle (6.7, 2.70);
  \node[below, font=\scriptsize, gray!70!black] at (6.35, 0) {$p_6$};

  \draw[orange!85!black, very thick, dashed] (0, 1.35) -- (6.8, 1.35);
  \node[left, font=\footnotesize, orange!80!black] at (0, 1.35) {$\theta$};
  \draw[green!50!black, dotted, thick] (0, 1.80) -- (6.8, 1.80);
  \node[left, font=\scriptsize, green!45!black] at (0, 1.80) {$\theta+\delta$};

  \node[right, font=\scriptsize, align=left] at (7.1, 2.35) {\textcolor{gray!70!black}{saturated ($y=1$), never touched}};
  \draw[<-, gray!70!black] (6.72, 2.35) -- (7.08, 2.35);

  \node[right, font=\scriptsize, align=left, red!70!black] at (7.1, 1.58) {test $\sigma+\delta\le f(\theta+\delta)$\\fails $\Rightarrow$ stop};
  \draw[<-, red!70!black] (3.45, 1.58) -- (7.08, 1.58);

  \node[right, font=\scriptsize, align=left, green!45!black] at (7.1, 0.85) {raised neighbours end\\at $\theta$ or $\theta+\delta$};
  \draw[<-, green!50!black] (2.35, 1.58) -- (2.55, 0.85) -- (7.08, 0.85);
\end{tikzpicture}
\caption{One arrival of \proc{LazyArrive}. Lowest earlier neighbours are raised
one $\delta$-step at a time (green blocks) until the next step would exceed the
budget. Every earlier neighbour ends at level at least $\theta$, every raised
one at $\theta$ or $\theta+\delta$, and saturated neighbours (grey) are never
touched.}
\label{fig:grid}
\end{figure}
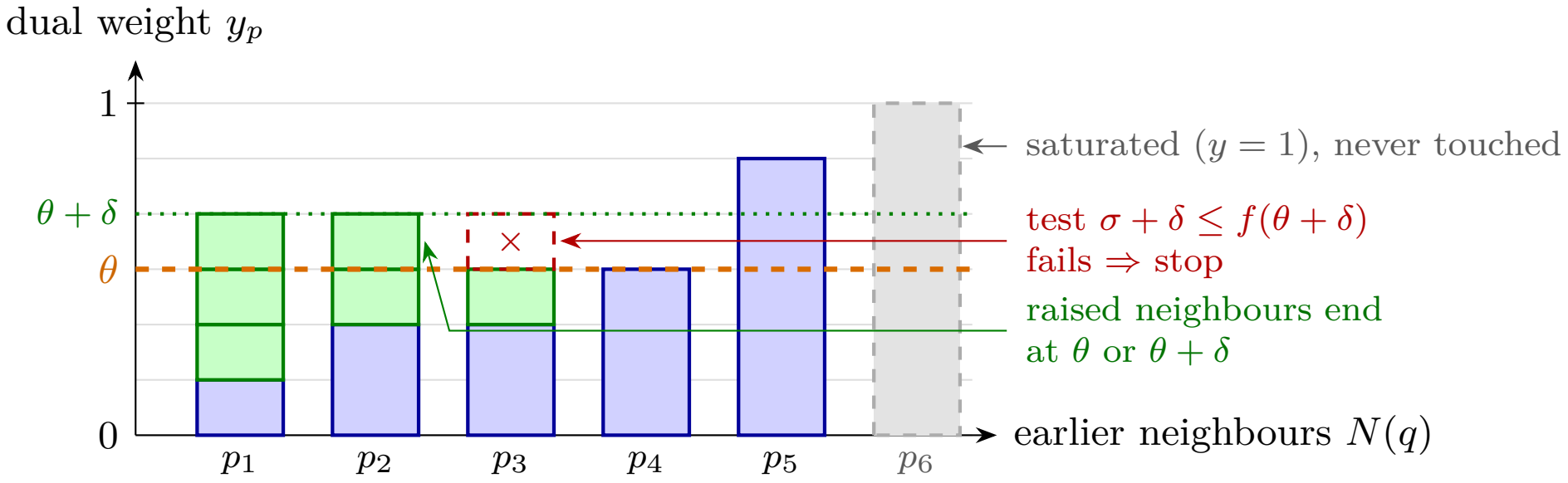

\proc{LazyArrive} (Algorithm~\ref{alg:lazy}, Figure~\ref{fig:grid}) is
water-filling in steps of $\delta$. It differs from the continuous rule in two
places.
\begin{itemize}
\item \emph{The water rises one step at a time.} The rule repeatedly takes a
lowest earlier neighbour, at level $z$ say (ties broken by vertex id), and
raises it by $\delta$. It stops when $z=1$, or when the next step would exceed
the budget at the level it reaches, that is, when $\sigma+\delta>f(z+\delta)$.
At the end, $\theta$ is the lowest level among the neighbours, and $\Delta_p$
is the amount by which $p$ was raised.
\item \emph{The price is rounded.} The continuous rule pays $F(\theta)/\beta$
per unit of raise. The grid rule pays
\begin{equation}\label{eq:tables}
M(\theta)\ :=\ \left\lfloor\frac{F(\theta^+)}{\beta\,\delta}\right\rfloor\delta ,
\qquad\text{so that}\qquad
\frac{F(\theta^+)}{\beta}-\delta\ \le\ M(\theta)\ \le\ \frac{F(\theta^+)}{\beta},
\end{equation}
where $\theta^+:=\min(1,\theta+\delta)$. The price is taken at $\theta^+$ rather
than at $\theta$ because a raised neighbour may end one step above $\theta$
(Lemma~\ref{lem:lazyone}(i)), and the feasibility argument needs the price to
be at most $F/\beta$ at the level where the neighbour ends.
\end{itemize}

\begin{algorithm}[ht]
\caption{\proc{LazyArrive}$(q,N(q))$: the arrival rule on the grid $G_\delta=\delta\mathbb{Z}\cap[0,1]$.}
\label{alg:lazy}
\small
\begin{algorithmic}[1]
\State $\sigma\gets0$;\ \ $\Delta_p\gets0$ for all $p\in N(q)$
\While{$N(q)\ne\emptyset$}
  \State $z\gets\min_{p\in N(q)} y_p$
  \State \textbf{if} $z=1$ \textbf{or} $\sigma+\delta>f(z+\delta)$ \textbf{then break}
  \State $p\gets$ the vertex in $N(q)$ with $y_p=z$ of smallest id
  \State $y_p\gets y_p+\delta$;\ \ $\Delta_p\gets\Delta_p+\delta$;\ \ $\sigma\gets\sigma+\delta$
\EndWhile
\State $\theta\gets\min_{p\in N(q)} y_p$ (or $1$ if $N(q)=\emptyset$);\ \ $y_q\gets1-\theta$
\State \textbf{for} each $p\in N(q)$ with $\Delta_p>0$ \textbf{do}\ \ $x_{pq}\gets\Delta_p\cdot M(\theta)$
\end{algorithmic}
\end{algorithm}

\paragraph{Exact arithmetic.}
The functions $f$ and $F$ enter the algorithm only through two tables, indexed
by the $1/\delta+1$ grid levels $z\in G_\delta$: the integers
$\lfloor f(z)/\delta\rfloor$ and $M(z)/\delta$. Indeed $\sigma+\delta$ is a
multiple of $\delta$, so the test $\sigma+\delta\le f(z+\delta)$ at line~4 is
the integer comparison
$(\sigma+\delta)/\delta\le\lfloor f(z+\delta)/\delta\rfloor$. The tables depend
only on the constant $\delta$; they are part of the description of the
algorithm and are not computed at run time (tabulating them is a one-off computation that depends only on $\delta$).

\medskip
In the continuous rule, every arrival spends exactly its budget unless the
water reaches level~$1$. The next lemma is what remains of this on the grid,
and it is the only place where the loop of Algorithm~\ref{alg:lazy} is
analysed.

\begin{lemma}[One arrival]\label{lem:lazyone}
Consider a call of Algorithm~\ref{alg:lazy}, with final level $\theta$ and
total raise $\sigma=\sum_p\Delta_p$.
\begin{enumerate}[label=\textup{(\roman*)}]
\item \emph{Shape.} Every $p\in N(q)$ ends at level $y_p\ge\theta$, and every
raised one \textup{(}$\Delta_p>0$\textup{)} at level $y_p\le\theta^+$.
\item \emph{No overspending.} $\sigma\le f(\theta)$.
\item \emph{Almost no underspending.} If $\theta<1$, then
$\sigma>f(\theta)-(1+L_f)\,\delta$ and $\sigma>f(1)-\delta$.
\end{enumerate}
\end{lemma}

\begin{proof}
(i) The first claim is the definition of $\theta$ at line~7. No vertex at level
$1$ is raised, so every level stays at most $1$. Suppose a raised neighbour
$p$ ended at $y_p\ge\theta+2\delta$. When $p$ was last raised, from
$y_p-\delta\ge\theta+\delta$, it was a lowest neighbour, so all neighbours
were at level at least $\theta+\delta$ then, and hence also at the end. This
contradicts the definition of $\theta$.

(ii) We may assume $\sigma>0$. Consider the last raise, from $z$ to $z+\delta$.
It passed the test at line~4, so the final total satisfies
$\sigma\le f(z+\delta)$. The raised vertex stays at $z+\delta$, so
$\theta\le z+\delta$, and $f(z+\delta)\le f(\theta)$ because $f$ is decreasing.

(iii) If $\theta<1$, the loop ended at line~4 with $z=\theta<1$, so the budget
test failed: $\sigma>f(\theta+\delta)-\delta$. Here $\theta+\delta\le1$,
because $\theta<1$ lies on the grid. For the first bound, $|f'|\le L_f$ on
$[0,1]$ (Lemma~\ref{lem:f}) and the mean value theorem give
$f(\theta)-f(\theta+\delta)\le L_f\delta$, hence
\[
\sigma\ >\ f(\theta+\delta)-\delta\ \ge\ f(\theta)-L_f\delta-\delta\ =\ f(\theta)-(1+L_f)\,\delta .
\]
For the second, $f$ is decreasing, so $f(\theta+\delta)\ge f(1)$ and
$\sigma>f(1)-\delta$.
\end{proof}

\subsection{Proof of Theorem~\ref{thm:lazy}}\label{app:proof}

\paragraph{Reminder of Theorem~\ref{thm:lazy}.} 
Fix a power of two $\delta\in(0,2^{-10}]$. There is a deterministic arrival rule
\proc{LazyArrive}$(q,N(q))$, running in $O((|N(q)|+1)/\delta)$ word-RAM
operations when vertex $q$ arrives with earlier neighbours $N(q)$, that
maintains exact edge weights $x_e\in\delta^2\mathbb{Z}_{\ge0}$ that are never overwritten and vertex weights $y_v\in\delta\mathbb{Z}\cap[0,1]$
that are initially $0$ and never decrease, reading and writing only $y_q$ and $y_p,x_{pq}$ for
$p\in N(q)$. On any graph $H$ in any arrival order:
\begin{enumerate}[label=(\alph*)]
\item every vertex load $x(v):=\sum_{e\ni v}x_e$ stays at most $1$, so $x$ is a
fractional matching at all times;
\item at the end, $|x|\ge r_\delta\,\mu(H)$ and
$\sum_v y_v\le(\beta+77\delta)\,|x|$, where
$r_\delta:=1/(\beta+77\delta)$;
\item every vertex is incident to at most $2/\delta$ edges $e$ with $x_e>0$;
\item every arrival that sets $y_q>0$ adds at least $0.062$ to $|x|$;
\item \emph{(Invisibility)} call a vertex $p$ \emph{saturated} if $y_p=1$ and
\emph{unsaturated} if $y_p<1$, and let $\mathrm{Sat}$ be the set of saturated
vertices. Then \proc{LazyArrive}$(q,N(q))$ and
\proc{LazyArrive}$(q,N(q)\setminus\mathrm{Sat})$ make the same changes to
$(x,y)$, in the same order. Call an arrival \emph{idle} if it changes no value
in $(x,y)$ and \emph{active} otherwise. An arrival is idle if and only if all
its earlier neighbours are saturated, and any active arrival with $y_q=0$
saturates at least one earlier neighbour.
\end{enumerate}

We prove the parts in order of difficulty. The preliminary claims and
parts~(e) and~(c) are bookkeeping and do not involve $f$. Part~(a) is Wang and
Wong's feasibility argument, which goes through unchanged because the grid
rule never overspends. Part~(b) is the heart of the theorem: it is their dual
accounting with one new error term, coming from the underspending. Part~(d) is
then immediate.

\paragraph{Numerical values.}
The proofs below are written with the constants $L_f=1/f(0)$ and
$L_F=1/f(1)$ of Lemma~\ref{lem:f}. Numbers enter only at the end of
parts~(b) and~(d), and only through the following bounds, valid for
$\delta\le2^{-10}$:
\begin{equation}\label{eq:numbers}
L_f\le1.111,\qquad L_F\le8.21,\qquad \beta\le1.9008,\qquad
f(1)-\delta\ge0.1209,\qquad \frac1\beta-\delta\ge0.5251 .
\end{equation}

\paragraph{Preliminary claims.}
Algorithm~\ref{alg:lazy} is deterministic, reads and writes only $y_q$ and
$y_p,x_{pq}$ for $p\in N(q)$, writes each edge weight once, and never decreases
a vertex weight. Every $y_v$ lies in $G_\delta$ and $M(\theta)$ in
$\delta\mathbb{Z}_{\ge0}$, so every $x_{pq}=\Delta_pM(\theta)$ lies in
$\delta^2\mathbb{Z}_{\ge0}$, and by the paragraph on exact arithmetic all
operations are on integers of $O(\log(1/\delta))$ bits. Each iteration of the
loop raises $\sigma$ by $\delta$, and $\sigma\le f(\theta)\le f(0)<1$ by
Lemma~\ref{lem:lazyone}(ii); so there are fewer than $1/\delta$ iterations,
each taking $O(|N(q)|+1)$ time. This gives the running time
$O((|N(q)|+1)/\delta)$.

\paragraph{Part (e): invisibility.}
A saturated neighbour is never raised, and it is never the lowest neighbour
while an unsaturated one is present. So if $N(q)$ contains an unsaturated
vertex, then removing $\mathrm{Sat}$ from $N(q)$ changes none of the minima at
lines~3 and~7, hence none of the tests, raised vertices, or written values. If
all of $N(q)$ is saturated, the loop breaks at once with $\theta=1$ and nothing
is written, exactly as for $N(q)=\emptyset$. This proves the first claim, and
shows that an arrival with all earlier neighbours saturated is idle.
Conversely, let some $p\in N(q)$ be unsaturated. If $\theta<1$, the arrival
sets $y_q=1-\theta>0$. If $\theta=1$, then $p$ ends at level $1$ by
Lemma~\ref{lem:lazyone}(i), so it was raised and became saturated. Either way
the arrival is active, and in the second case, which is the case $y_q=0$, it
saturates an earlier neighbour.

\paragraph{Part (c): few positive edges.}
A positive edge at $v$ is created either by the arrival of $v$ or by a later
arrival. The arrival of $v$ raises each of the neighbours it pays by at least
$\delta$, with total raise $\sigma<1$, so it creates fewer than $1/\delta$
positive edges. Each later arrival that creates a positive edge at $v$ raises
$y_v\le1$ by at least $\delta$, so there are at most $1/\delta$ of these. Together this is at most $2/\delta$.

\paragraph{Part (a): loads stay at most $1$.}
This is the feasibility argument of Section~\ref{app:wwrule}. Let $u$ arrive at
level $\theta$, so that $y_u$ starts at $w:=1-\theta$. The arrival gives $u$
the load
\[
\sigma\,M(\theta)\ \le\ f(\theta)\,\frac{F(\theta^+)}{\beta}\ \le\
\frac{f(\theta)\,F(\theta)}{\beta}\ =\ \frac{f(1-w)+w}{\beta},
\]
by Lemma~\ref{lem:lazyone}(ii), the upper bound in~\eqref{eq:tables}, and the
monotonicity of $F$. Now suppose a later arrival, with final level $\theta'$,
raises $y_u$ from $y$ to $y'$. Then $y'\le\theta'^+$ by
Lemma~\ref{lem:lazyone}(i), so
$M(\theta')\le F(\theta'^+)/\beta\le F(y')/\beta$, and the load added to $u$ is
\[
(y'-y)\,M(\theta')\ \le\ (y'-y)\,\frac{F(y')}{\beta}\ \le\
\frac1\beta\int_y^{y'}F(s)\,ds ,
\]
again because $F$ is decreasing. The intervals $[y,y']$ of different arrivals
do not overlap and lie in $[w,1]$. Summing, and applying~(F3),
\[
x(u)\ \le\ \frac1\beta\Bigl(f(1-w)+w+\int_w^1F(s)\,ds\Bigr)\ =\ 1 .
\]

\paragraph{Part (b): the ratio.}
As in Section~\ref{app:wwrule}, $y$ covers every edge of $H$ at the end: right
after the arrival of $q$, every $p\in N(q)$ has $y_p\ge\theta$
(Lemma~\ref{lem:lazyone}(i)) and $y_q=1-\theta$, and $y$ never decreases.
Summing $y_p+y_q\ge1$ over a maximum matching gives $\sum_vy_v\ge\mu(H)$. Both
claims of part~(b) therefore follow once we show that every arrival satisfies
\begin{equation}\label{eq:perarrival}
\Delta\!\sum_vy_v\ \le\ (\beta+C\delta)\,\Delta|x|
\qquad\text{with}\qquad
C\ :=\ \frac{1}{1/\beta-\delta}\Bigl(\frac{L_f(1+L_f)}{f(1)-\delta}+L_F+\beta\Bigr)\ \le\ 77,
\end{equation}
where $\Delta$ denotes the increase during the arrival.

Fix an arrival with final level $\theta$ and total raise $\sigma$. If
$\sigma=0$ and $\theta=1$, nothing changes, so assume otherwise. The arrival
increases $\sum_vy_v$ by $\sigma+(1-\theta)$ and $|x|$ by $\sigma M(\theta)$.
In the continuous rule these two increases were tied together by
$\sigma F(\theta)=\sigma+(1-\theta)$, which used $\sigma=f(\theta)$. For a
general $\sigma$, the definition~\eqref{eq:F} of $F$ gives instead
\[
\sigma\,F(\theta)\ =\ \sigma+(1-\theta)\,\frac{\sigma}{f(\theta)}
\ =\ \sigma+(1-\theta)\;-\;(1-\theta)\,\frac{f(\theta)-\sigma}{f(\theta)} .
\]
On the other hand, the lower bound in~\eqref{eq:tables} and $|F'|\le L_F$ give
$\beta M(\theta)\ge F(\theta^+)-\beta\delta\ge F(\theta)-(L_F+\beta)\delta$.
Combining the two,
\begin{equation}\label{eq:gap}
\Delta\!\sum_vy_v-\beta\,\Delta|x|\ \le\
\underbrace{(1-\theta)\,\frac{f(\theta)-\sigma}{f(\theta)}}_{\text{underspending}}
\;+\;\underbrace{(L_F+\beta)\,\delta\sigma}_{\text{rounding}} .
\end{equation}
The rounding term is already proportional to $\sigma$. The underspending term
vanishes when $\theta=1$. When $\theta<1$, we have
$(1-\theta)/f(\theta)=|f'(1-\theta)|\le L_f$ by~(F1), and
$f(\theta)-\sigma<(1+L_f)\delta$ by Lemma~\ref{lem:lazyone}(iii), so the
underspending term is less than $L_f(1+L_f)\,\delta$. This is an absolute error
rather than one proportional to $\sigma$, and here the second bound of
Lemma~\ref{lem:lazyone}(iii) is needed: an arrival with $\theta<1$ has
$\sigma>f(1)-\delta$, so the error is at most
$L_f(1+L_f)\,\delta\sigma/(f(1)-\delta)$. In both cases the right-hand side
of~\eqref{eq:gap} is at most
$\bigl[L_f(1+L_f)/(f(1)-\delta)+L_F+\beta\bigr]\,\delta\sigma$. Finally
$F\ge1$, so $\Delta|x|=\sigma M(\theta)\ge \sigma ( F(\theta^+)/\beta - \delta)\ge\sigma(1/\beta-\delta)$
by~\eqref{eq:tables}, which converts $\sigma$ into $\Delta|x|$ and
proves~\eqref{eq:perarrival} with the stated $C$. By~\eqref{eq:numbers},
\[
C\ \le\ \frac{1}{0.5251}\Bigl(\frac{1.111\cdot2.111}{0.1209}+8.21+1.9008\Bigr)\ <\ 57\ \le\ 77 .
\]
Summing~\eqref{eq:perarrival} over all arrivals gives
$\sum_vy_v\le(\beta+77\delta)\,|x|$, and with $\sum_vy_v\ge\mu(H)$ we obtain
$|x|\ge\mu(H)/(\beta+77\delta)=r_\delta\,\mu(H)$.

\paragraph{Part (d): arrivals with $y_q>0$.}
An arrival sets $y_q=1-\theta>0$ exactly when $\theta<1$. Then
$\sigma>f(1)-\delta$ by Lemma~\ref{lem:lazyone}(iii) and
$M(\theta)\ge1/\beta-\delta$ as in part~(b), so by~\eqref{eq:numbers} the
arrival adds $\sigma M(\theta)\ge0.1209\cdot0.5251>0.062$ to $|x|$. This
completes the proof of Theorem~\ref{thm:lazy}. \qed